\documentclass[twocolumn,trackchanges]{aastex702}

\usepackage{appendix}

\newcommand{\arii}{\,[\ion{Ar}{2}] $\lambda$\,6.985\,\um}
\newcommand{\ariii}{\,[\ion{Ar}{3}] $\lambda$\,8.991\,\um}
\newcommand{\siv}{\,[\ion{S}{4}] $\lambda$\,10.511\,\um}
\newcommand{\neii}{\,[\ion{Ne}{2}] $\lambda$\,12.814\,\um}
\newcommand{\arv}{\,[\ion{Ar}{5}] $\lambda$\,13.1022\,\um}
\newcommand{\nev}{\,[\ion{Ne}{5}] $\lambda$\,14.32\,\um}
\newcommand{\clii}{\,[\ion{Cl}{2}] $\lambda$\,14.3678\,\um}
\newcommand{\neiii}{\,[\ion{Ne}{3}] $\lambda$\,15.555\,\um}
\newcommand{\siii}{\,[\ion{S}{3}] $\lambda$\,18.713\,\um}
\newcommand{\oiv}{\,[\ion{O}{4}] $\lambda$\,25.89\,\um}
\newcommand{\mgiv}{\,[\ion{Mg}{4}] $\lambda$\,4.488\,\um}
\newcommand{\arvi}{\,[\ion{Ar}{6}] $\lambda$\,4.5295\,\um}

\newcommand{\Msun}{\,M$_\sun$}
\newcommand{\kms}{\,km\,s$^{-1}$}
\newcommand{\um}{\,$\mu$m}

\usepackage{hyperref}

\begin{document}

\title{Investigating the Heart of Cassiopeia A: High Resolution Mapping\\ of the Unshocked Ejecta with \emph{JWST}}

\author[0000-0003-0913-4120]{Danielle Dickinson}
\affiliation{Department of Physics and Astronomy, Purdue University, 525 Northwestern Ave, West Lafayette, IN 47907, USA}
\email{dickinsd@purdue.edu}

\author[0000-0002-0763-3885]{Dan Milisavljevic}
\affiliation{Department of Physics and Astronomy, Purdue University, 525 Northwestern Ave, West Lafayette, IN 47907, USA}
\affiliation{Institute for Physical Artificial Intelligence, Purdue University, West Lafayette, IN 47907, USA}
\email{dmilisav@purdue.edu}

\author[0000-0002-3362-7040]{J. Martin Laming}
\affiliation{Space Science Division, Code 7684, Naval Research Laboratory, Washington DC 20375, USA}		
\email{j.laming@nrl.navy.mil}

\author[0000-0003-2836-540X]{Salvatore Orlando}
\affiliation{INAF – Osservatorio Astronomico di Palermo, Piazza del Parlamento 1, 90134 Palermo, Italy}	
\email{salvatore.orlando@inaf.it}

\author[0000-0001-7380-3144]{Tea Temim}
\affiliation{Columbia Astrophysics Laboratory, Columbia University, 538 West 120th Street, New York, NY 10027, USA}			
\email{tea.temim@columbia.edu}

\author[0000-0002-7868-1622]{John C.\ Raymond}			
\affiliation{Center for Astrophysics $\vert$ Harvard \& Smithsonian, 60 Garden Street, Cambridge, MA 02138, USA}			
\email{jraymond@cfa.harvard.edu}

\author[0000-0003-3829-2056]{Robert Fesen}			
\affiliation{6127 Wilder Lab, Department of Physics and Astronomy, Dartmouth College, Hanover, NH 03755, USA}			
\email{robert.fesen@dartmouth.edu}

\author[0000-0001-9419-6355]{Ilse De Looze}
\affiliation{Department of Physics and Astronomy, Ghent University, Proeftuinstraat 86, N3, B-9000 Ghent, Belgium}				
\email{ilse.delooze@ugent.be}

\author[0000-0001-8403-8548]{Richard G. Arendt}
\affiliation{Center for Space Sciences and Technology, University of Maryland, Baltimore County, Baltimore, MD 21250, USA}	
\affiliation{Code 665, NASA/GSFC, 8800 Greenbelt Road, Greenbelt, MD 20771, USA}
\affiliation{Center for Research and Exploration in Space Science and Technology, NASA/GSFC, Greenbelt, MD 20771, USA}		
\email{richard.g.arendt@nasa.gov}

\author[0000-0002-2755-1879]{Bon-Chul Koo}
\affiliation{Department of Physics and Astronomy, Seoul National University, Seoul 08861, Republic of Korea}				
\email{koo@astro.snu.ac.kr}

\author{Grace Katz}
\affiliation{Department of Physics and Astronomy, Purdue University, 525 Northwestern Ave, West Lafayette, IN 47907, USA}			
\email{gracekatz245@gmail.com}

\author[0000-0002-0831-3330]{Hans-Thomas Janka}
\affiliation{ Max Planck Institute for Astrophysics, Karl-Schwarzschild-Str.~1, 85748 Garching, Germany}					
\email{thj@mpa-garching.mpg.de}

\author[0000-0001-8073-8731]{Bhagya~M.~Subrayan}
\affiliation{Steward Observatory, University of Arizona, 933 North Cherry Avenue, Tucson, AZ 85721-0065, USA}				
\email{bsubrayan@arizona.edu}

\author[0000-0002-8360-0831]{Kathryn E. Weil}
\affiliation{Department of Physics and Astronomy, Purdue University, 525 Northwestern Ave, West Lafayette, IN 47907, USA}				
\email{keweil720@gmail.com}

\author[0000-0003-2624-0056]{Chris Fryer}
\affiliation{Center for Nonlinear Studies, Los Alamos National Laboratory, Los Alamos, NM 87545 USA}
\affiliation{Department of Physics, The George Washington University, Washington, DC 20052, USA}		
\email{fryer@lanl.gov}

\author[0000-0001-5510-2424]{Nathan Smith}
\affiliation{Steward Observatory, University of Arizona, 933 N. Cherry Avenue, Tucson, AZ 85721, USA}			
\email{nathans@as.arizona.edu}

\author[0000-0002-7507-8115	]{Daniel Patnaude}
\affiliation{Smithsonian Astrophysical Observatory, 60 Garden St, Cambridge, MA 02138}	
\email{dpatnaude@cfa.harvard.edu}

\author[0000-0002-6986-6756]{Patrick Slane}
\affiliation{Center for Astrophysics | Harvard \& Smithsionian, 60 Garden St., Cambridge, MA 02138}	
\email{slane@cfa.harvard.edu}

\author[0000-0002-4410-5387]{Armin Rest}
\affiliation{Space Telescope Science Institute, 3700 San Martin Dr., Baltimore, MD 21218, USA}		
\affiliation{Department of Physics and Astronomy, Johns Hopkins University, Baltimore, MD 21218, USA}
\email{arest@stsci.edu}

\author[0000-0003-1415-5823]{Paul P. Plucinsky}
\affiliation{Center for Astrophysics | Harvard \& Smithsionian, 60 Garden St., Cambridge, MA 02138}		
\email{plucinsky@cfa.harvard.edu}

\author[0000-0003-2379-6518]{William P. Blair}
\affiliation{The William H. Miller III Department of Physics and Astronomy,  Johns Hopkins University, 3400 N. Charles Street, Baltimore, MD 21218, USA}		
\email{wblair@jhu.edu}

\author[0000-0002-5529-5593]{Mikako Matsuura}
\affiliation{Cardiff Hub for Astrophysics Research and Technology (CHART) Department of Physics and Astronomy School of Physical, Chemical and Environmental Sciences (PACES) Cardiff University Queen's Buildings, The Parade, Cardiff CF24 3AA, UK}		
\email{MatsuuraM@cardiff.ac.uk}

\author[0000-0002-3036-0184]{Florian Kirchschlager}
\affiliation{Department of Physics and Astronomy, Universiteit Gent, Proeftuinstraat 86 N3, B-9000 Ghent, Belgium}	
\affiliation{Hamburger Sternwarte, University of Hamburg, Gojenbergsweg 112, 21029 Hamburg, Germany}				
\email{florian.kirchschlager@ugent.be}

\author[0000-0003-3398-0052]{Haley L. Gomez}
\affiliation{Department of Physics and Astronomy, Cardiff University, Queens Buildings, The Parade, CF24 3AA, Wales, UK}		
\email{GomezH@cardiff.ac.uk }

\author[0000-0003-1349-6538]{J. Craig Wheeler}
\affiliation{Department of Astronomy, The University of Texas at Austin, 2515 Speedway, C1400 ·Austin, TX 78712-1205}			
\email{wheel@astro.as.utexas.edu}

\author{Niharika Sravan}
\affiliation{Department of Physics, Drexel University, Philadelphia, PA 19104, USA}		
\email{niharika.sravan@gmail.com}

\begin{abstract}
We present \emph{JWST} observations using NIRSpec and MIRI-MRS of the central region of the young ($\sim350$ yr) O-rich supernova remnant (SNR) Cassiopeia A (Cas~A), focusing on the three‑dimensional distribution and physical conditions of the unshocked ejecta that preserve the dynamical imprint of the core collapse explosion of a massive progenitor largely stripped of its hydrogen envelope. Using the MIRI–MRS IFU data we reconstruct, at $\approx0.2^{\prime\prime}$ spatial resolution and spectral resolving power $R\approx1630$–3710, the morphology and kinematics of ten ionic species across two pencil-beam columns of interior material. Four complementary NIRSpec fixed‑slit spectra reveal and characterize emission from [\ion{Mg}{4}]\,$\lambda$\,4.488\,\um, [\ion{Ar}{6}]\,$\lambda$\,4.5295\,\um, and three unidentified emission lines that trace the unshocked ejecta.  Line fluxes combined with photoionization balance models indicate that the chemical abundances of the densest unshocked filaments are dominated by a Si/S/Ar-rich composition. The filament properties are consistent with turbulent mixing of the progenitor’s O shell with neutrino‑ and radioactively-heated material, but the ejecta morphology requires an additional source of large‑scale asymmetry. A shell merger in the progenitor could supply this asymmetry and is supported by the derived Si/S/Ar-rich ejecta abundances. Finally, we identify a bubble‑like feature emitting [\ion{Ar}{6}]\,$\lambda$\,4.5295\,\um\ and [\ion{Cl}{2}]\,$\lambda$\,14.3678\,\um\  surrounding the location of the central compact object (CCO), which may indicate a previously unrecognized interaction between the young neutron star and the innermost ejecta, not unlike that recently uncovered in SN 1987A. 
\end{abstract}

\keywords{\uat{Supernova remnants}{1667}, \uat{Core-collapse supernovae}{304}, \uat{Chemical abundances}{224}, \uat{High energy astrophysics}{739}}

\section{Introduction} \label{sec:intro}

\begin{figure*}[t!]
    \centering
    \includegraphics[width=\textwidth]{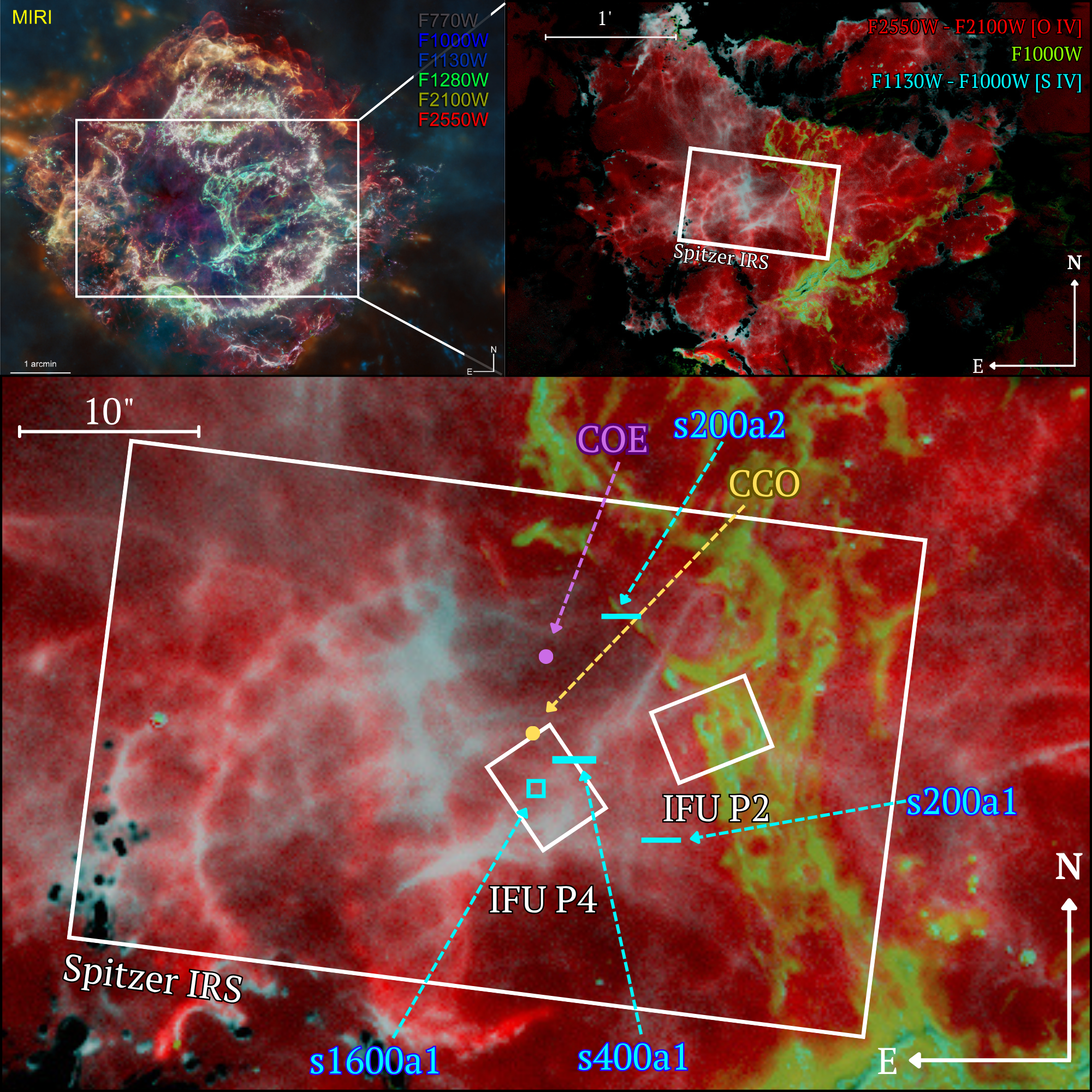}
    \caption{\emph{Top Left: }False color image of Cas A adapted from \citet{milisav2024_casa_jwst}. The field of view of the top right panel is shown in white. \emph{Top Right:} Enlarged, composite \emph{JWST MIRI} image of Cas A (Red: F2550W - F2100W sensitive to \oiv, Green: F1000W, Blue: F1130W - F1000W sensitive to \siv). A mask has been applied over the main shell to emphasize the interior region. Also shown is the footprint of Spitzer IRS long channel spectral mapping in white \citep{isensee10}. \emph{Bottom:} Composite \emph{JWST MIRI} image of Cas A with locations of MIRI/MRS IFUs (white) and NIRSpec slits (cyan) identified. The location of the  CCO is shown by a yellow circle. The location of the center of expansion (COE) is denoted with a purple circle \citep{thor01}.}
    \label{fig: rgb}
\end{figure*}

The final stages of massive stellar evolution and the detailed dynamics of their explosive deaths are challenging to observe directly, yet they are essential for understanding core‑collapse supernovae (CCSNe) and their role in shaping the Universe. The ejecta of CCSNe are enriched by stellar and explosive nucleosynthesis \citep{hl03} and retain the imprint of progenitor structure \citep{ba94,ba98,sw14}, explosion physics \citep{orlando2021}, and radioactive decay, thereby preserving a long‑lasting record of these processes (see review in \citealt{jerkstrand26}). 

Core-collapse supernova remnants (SNRs) enable spatially-resolved studies of SNe and SN ejecta. Cassiopeia A (Cas A) is one instance where its youth ($\sim$350 years old; \citealt{fesen2006a}), proximity (3.4 kpc$^{+0.3}_{-0.1}$; \citealt{reed95,alarie2014}), and known SN classification (Type IIb; \citealt{krause2008}) make it optimal to constrain its progenitor mass loss history, asymmetric explosion \citep{rest2011}, and formation of its central compact object (CCO; \citealt{tananbaum99,chakrabarty01}).

\begin{figure*}[t!]
    \centering
    \includegraphics[width=.9\textwidth]{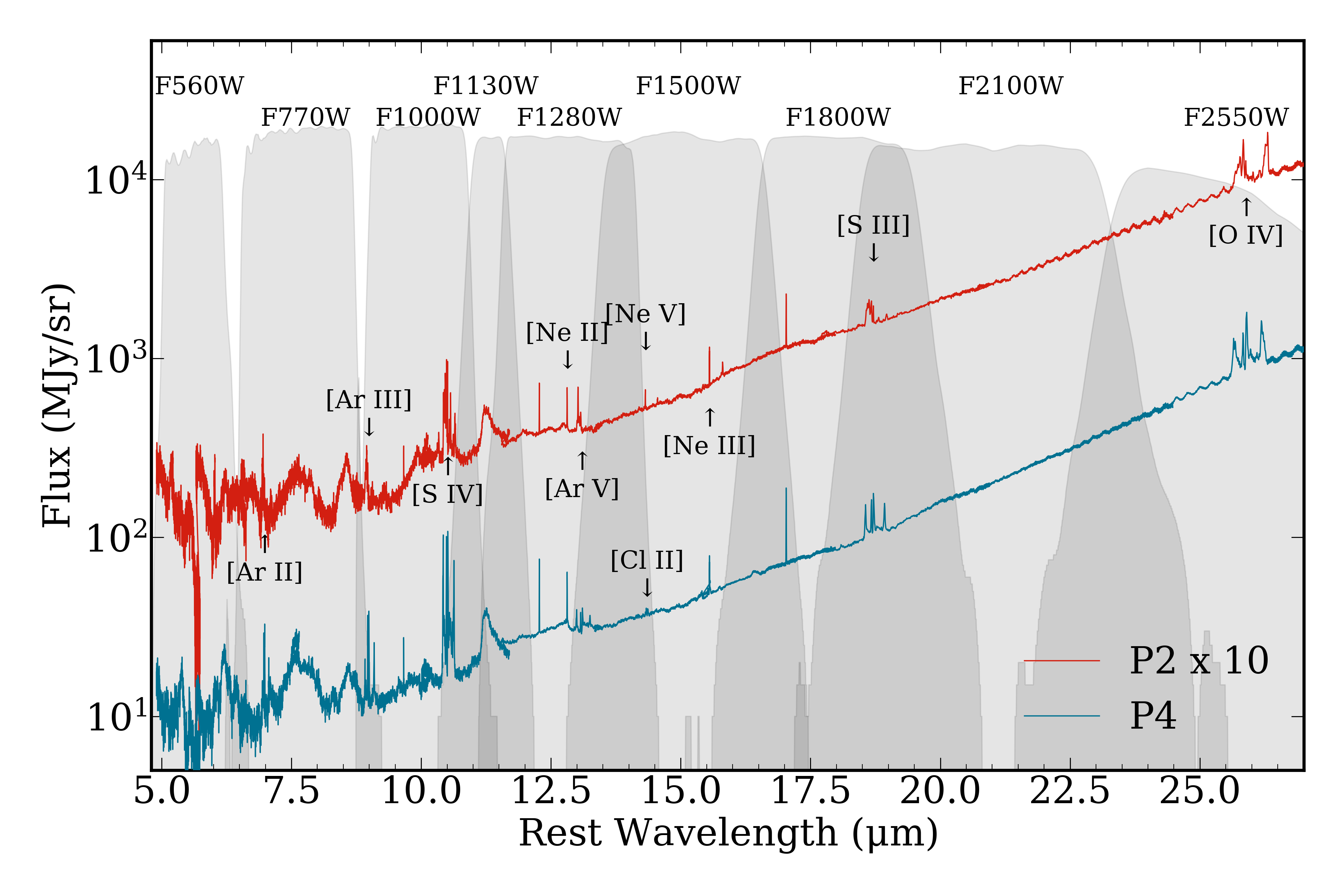}
    \caption{MIRI/MRS IFU spectra of P4 and P2 extracted across the field of view shared by all channels. Overplotted are the transmission profiles of \emph{JWST MIRI} filters.}
    \label{fig:extracted}
\end{figure*}

In Cas A, the reverse shock (RS) of the SN has yet to sweep up the total SN ejecta, leaving $\sim 0.47^{+0.47}_{-0.28}\,$\Msun\ of RS-photoionized ``unshocked'' interior ejecta (IE; \citealt{laming_temim_2020}) in the center of the debris field. The X‑ray bright, shocked ejecta are compressed, heated, and dynamically reshaped by their interaction with the RS, and their interpretation is complicated by uncertainties in shock physics, ion–electron equilibration, and non‑equilibrium ionization conditions. In contrast, the IE has experienced minimal interaction with its surroundings, has not been processed by the RS, and forms coherent, multiscale structures that link the remnant's center to the shocked ejecta \citep{milisavljevic2015}. As a result, this unshocked material retains much of the dynamical imprint of the original explosion and provides an ideal environment for investigating the physics of the core‑collapse event.

\begin{deluxetable*}{ccllcc}[t!]
\linespread{1.0}
\setlength{\tabcolsep}{7pt} 
\tablecaption{Fixed Slit Observations \label{tab: FS obs}}
\tablecolumns{1}
\tablehead{Slit Name &	Coordinate	&	Width	&	Length& Right Ascension& Declination\\ && ($^{\prime\prime}$) & ($^{\prime\prime}$)&&}
\startdata
         s1600a1  &    23:23:27.91 +58:48:37.89    &    1.6    &    1.6&23h23m27.91s& +58d48m37.90s   \\
         s400a1  &   23:23:27.48 +58:48:40.40     &     0.4   &   3.65 &23h23m27.48s&+58d48m40.40s
    \\
         s200a1  &    23:23:26.49 +58:48:33.43    &   0.2     &   3.2   &23h23m26.49s&+58d48m33.43s \\
         s200a2  &    23:23:26.93 +58:48:53.11    &   0.2     &   3.2 &23h23m26.93s&+58d48m53.11s
    \\
\enddata
\end{deluxetable*}

The IE was first observed as a flattening in the spectral index of Cas A's nonthermal emission below 333 MHz, affecting only the central one arcminute of the remnant \citep{kassim95}. The RS was localized to a $\sim$2$^{\prime}$ circular rim, also referred to as the main shell, via a sharp jump in radio and X-ray line emissivity \citep{gotthelf01}.  The density jump, $\geq 100$\,cm$^{-3}$ to $\sim10^4$\,cm$^{-3}$, and dramatic change in the ionization state across the RS confirm the interior must be pre-shock ejecta \citep{smith09}. 

The cold unshocked ejecta, which have temperatures of order 100 K \citep{smith09,raymond18}, are most effectively studied in the infrared. Infrared spectroscopy provides access to these unshocked layers and allows detailed three‑dimensional reconstructions of their distribution. \citet{delaney10} mapped \emph{Spitzer} spectra across the entire remnant, identifying a tilted ``thick-disk" of [\ion{Si}{2}]\,$\lambda$34.82\,$\mu$m emission, and considered a flattened explosion where high-velocity material was ejected in a plane by jets or pistons. However, subsequent detections of \siii, \oiv, and \,[\ion{Si}{2}]\,$\lambda$\,34.82\,\um\ emission spanning velocities from $-4000$ to 5000\,km~s$^{-1}$ \citep{isensee10}, comparable to those of the reverse‑shocked ejecta \citep{milisavljevic2013,alarie2014}, challenged this interpretation. In combination with global 3D optical reconstructions of Cas A, the apparent ``flattened'' geometry is more naturally explained as a near‑tangent viewing effect, where ejecta are brightest along sightlines tangent to the reverse shock surface \citep{milisavljevic2013}. This interpretation does not require a physically flattened explosion but instead reflects excitation and projection effects in regions where the reverse shock encounters dense ejecta.

The three‑dimensional reconstructions presented in \citet{delaney10}, \citet{milisavljevic2013}, and \citet{alarie2014} reveal prominent ring‑like structures; these rings are thought to represent the RS-excited cross‑sections of cavities created by Ni-rich plumes that formed during the explosion and subsequently expanded due to the Ni‑bubble effect \citep{Li93,milisavljevic2013}, in which pressure from the decay of radioactive $^{56}$Ni and $^{56}$Co inflates plumes of ejecta and pushes them outward into surrounding, lighter-element layers \citep{Li93}. Multiple lines of evidence suggest that these plumes originated from asymmetric neutrino heating in the proto‑neutron‑star environment \citep{wong17}, which drove convection and mixed freshly synthesized material outward through the O- and S-rich shells \citep{orlando2021}. Observations in the near‑infrared further reinforce this picture by revealing that the unshocked ejecta possess a bubble‑like interior that transitions smoothly into the ringed morphology of the reverse-shocked material \citep{milisavljevic2015}. 

The largest-scale structure of the IE is composed of two large cavities (diameters $\approx 1.5-3$\,ly) that intersect via an S-shaped concentration of central emission that spans the length of the remnant \citep{milisavljevic2015}. Smaller-scale ($>0.01$\,pc) filaments and sheets contribute to the fine structure of the IE and are generally bright in Ar, O, S, and Si \citep{isensee10,milisav2024_casa_jwst}. High-resolution, 3D hydrodynamical models implementing a neutrino-driven explosion are capable of reproducing this filamentary ejecta structure \citep{orlando2021}. However, these models generally produce a cage‑like distribution with a large central void rather than the long, continuous filaments that span the full extent of the remnant as seen in observations \citep{milisav2024_casa_jwst,orlando25}.  This discrepancy suggests that additional explosion physics may be required. Possible contributors include magnetohydrodynamic jets \citep{Khokhlov_1999,Couch_2009} or significant deviations from spherical symmetry in the progenitor's internal structure. For example, a shell merger in the hours preceding explosion can drive mixing between O-Ne-Si layers, thereby imparting structural asymmetry, and may explain the coexistence of O-/Ne-rich and O-/Si-rich compact ejecta regions within Cas A \citep{sato25}.

Deeply embedded within the unshocked ejecta is an X-ray point source \citep{tananbaum99,chakrabarty01} that is presumed to be the remnant neutron star (NS). With steady X-ray emission and a predominantly thermal spectrum, this CCO is quiescent and does not have strong fallback accretion nor a pulsar wind nebula (PWN), as observed with many other SNRs \citep{blondin01}. The CCO in Cas A is among the youngest NSs detected and serves as a useful testbed for NS formation, the NS equation of state, and the interaction between NSs and their surrounding SN ejecta. Evidence for such an interaction has recently emerged in SN 1987A, whose compact object is even younger and long eluded detection. JWST NIRSpec and MIRI IFU spectroscopy of its central ejecta revealed a point source of narrow S, Cl, Ar, and Ca emission coincident with the explosion center, which photoionization models attribute to excitation by either a cooling NS (CNS) or a PWN \citep{fransson24}.

\begin{deluxetable}{ccc}[]
\linespread{1.0}
\setlength{\tabcolsep}{3pt} 
\caption{Emission lines identified in the extracted spectra of P2 and P4.}
\tablecolumns{3}
        \tablehead{Assumed Ion & Rest Wavelength & Transition}
\startdata
        $[$Ar\,{\small II}$]$ & 6.985\,$\mu$m & 2p$^5\, ^{2}$P$_{3/2}-$2p$^5\,^{2}$P$_{1/2}$\\
        $[$Ar\,{\small III}$]$ & 8.991\,$\mu$m & 3p$^4\, ^{3}$P$_{2}-$3p$^4\,^{3}$P$_{1}$ \\
        $[$S\,{\small IV}$]$ &   10.511\,$\mu$m& 3p$^{2}\, ^{2}$P$_{1/2}-$3p$^{2}\,^{2}$P$_{3/2}$ \\
        $[$Ne\,{\small II}$]$ & 12.814\,$\mu$m& 2p$^5\, ^{2}$P$_{3/2}-$2p$^5\,^{2}$P$_{1/2}$ \\
        $[$Ar\,{\small V}$]$ & 13.1022\,$\mu$m& 3p$^{2}\, ^{3}$P$_{0}-$3p$^{2}\,^{3}$P$_{1}$ \\
        $[$Ne\,{\small V}$]$ & 14.32\,$\mu$m& 2p$^{2}\,^{3}$P$_{0}-$2p$^{2}\,^{3}$P$_{1}$\\
        $[$Cl\,{\small II}$]$ & 14.3678\,$\mu$m & $3s^{2}3p^4\,^{3}\textrm{P}_2 \rightarrow 3s^{2}3p^{4}\,^{3}\textrm{P}_1$ \\
        $[$Ne\,{\small III}$]$ & 15.555\,$\mu$m& 2p$^4\,^{3}$P$_{2}-$2p$^4\,^{3}$P$_{1}$ \\
        $[$S\,{\small III}$]$ & 18.713\,$\mu$m& 3p$^{2}\,^{3}$P$_{0}-$3p$^{2}\,^{3}$P$_{2}$ \\
        $[$O\,{\small IV}$]$ & 25.89\,$\mu$m& 2p$\,^{2}$P$_{1/2}-$2p$\,^{2}$P$_{3/2}$
    \enddata
    \label{tab:lines}
\end{deluxetable}\label{tab:lines}

In this paper, we use \emph{JWST} observations of Cas A's unshocked ejecta to place new constraints on their densities, chemical abundances, and spatial variations, with the broader aim of refining our understanding of the explosion that produced the supernova remnant. We focus our analysis on the physical mechanisms responsible for introducing large-scale asymmetry in the progenitor. These diagnostics provide a framework for testing and improving core‑collapse explosion models. We describe the imaging and spectroscopic observations in Section \ref{sec: obs}. In Section \ref{sec: results} we present our identification and characterization of emission across 3–26 $\mu$m. In Section \ref{sec: disc}, we derive unshocked ejecta abundances using line fluxes and RS-driven photoionization balances, compare the results with hydrodynamical simulations, and discuss the possible heating of IE that lies in close proximity to the central compact object.

\section{Observations} \label{sec: obs}

The observations analyzed here were obtained with the Cycle 1 GO program ID \#1947, PI: D. Milisavljevic and originally presented in \citet{milisav2024_casa_jwst}. We focus on the two centrally located \emph{JWST MIRI}  MRS Integral Field Unit (IFU) spectra to constrain the density and chemical abundance fluctuations across columns.  We also analyze four fixed slit  (FS) spectra obtained by \emph{JWST} NIRSpec that sample different locations in the unshocked ejecta. The locations of these IFUs (denoted as P2 and P4) and fixed slits (denoted as s1600a1, s400a1, s200a1, and s200a2) are shown in Figure \ref{fig: rgb}. The false color images in the top right and bottom panel show the distributions of \siv\ and \oiv, as well as emission from the Green Monster (GM). The \siv\ and \oiv\ maps are the result of subtracting adjacent filters to remove the underlying dust continuum. We used arbitrary scaling factors to remove the GM from the subtractions, assuming the GM is dominated by dust near 10\,\um\ and 25\,\um. In reality, dust is still present in these subtractions, but Figure \ref{fig: rgb} serves as a reference indicating the general filamentary morphology of the unshocked ejecta.

The first IFU, which we refer to as P4, is located at 23:23:27.8999 +58:48:37.88 (J2000) and served as a ``deep-drilling" IFU with a total integration time of 3\,336\,s.
The other centrally-located IFU, named P2, is located at 23:23:25.9879 +58:48:43.46 (J2000) and was obtained with a total integration time of 1668\,s. This IFU overlaps with one pockmark structure in the GM (\citealt{vink_2024_casa}, \citealt{delooze24}). 

We used version $\texttt{1.18.0}$ of the $\texttt{jwst}$ module and the $\texttt{jwst\_1299.pmap}$ reference file for the calibration. Stage 1, 2 and 3 processing was performed on both cubes with default settings. Unlike in \citet{milisav2024_casa_jwst}, we did not run the $\texttt{jwst.residual fringe.ResidualFringStep}$ step prior to Stage 3 processing. Although a designated background was obtained in this program, it was taken three months after P4 which is too separated in time for a proper subtraction. Therefore, the master background step was also skipped for \emph{both} P2 and P4 for consistency. Figure \ref{fig:extracted} shows 1D extractions of both pointings. Overlaid are the transmission profiles of the \emph{JWST MIRI} filters, all of which were used for imaging in this program.

To reduce the FS spectroscopy, we also used version $\texttt{1.18.0}$ of the pipeline with the $\texttt{jwst\_1364.pmap}$ reference file. We used default settings but skipped the pixel-based background subtraction step during Stage 2 processing and master background subtraction in Stage 3. We used the G395M/F290LP disperser-filter combination, which has a wavelength range of 2.87-5.14\,\um\ and a nominal resolving power of $\sim1,000$. The slits vary in length from 1.6$^{\prime\prime}$ to 3.2$^{\prime\prime}$ and width from 0.2$^{\prime\prime}$ to 1.6$^{\prime\prime}$. The readout pattern used was NRSIRS2RAPID with four total integrations and two primary dither locations. The total exposure time was 1458s. 

Slit 1600a1 was positioned to overlap with P4, and we take advantage of the fact that the other slits in this mode remain open. These slits sample the north edge of P4 (s400a1), southwest of P4 (s200a1), and north of P4 (s200a2).  We do not use the s200b1 slit, since it is just south of the remnant and does not show Cas A-related emission. The coordinates for the center of each slit are listed in Table \ref{tab: FS obs} and are the mean of the corners of each slit, stated under $\texttt{S\_REGION}$ in the 2D spectra headers. The locations of the four other slits are also shown in Figure \ref{fig: rgb} and sample several limbs of unshocked ejecta.  We assume a world coordinate system (WCS) error of 100 mas, which is the general, radial one sigma blind pointing uncertainty\footnote{JWST user documentation on pointing performance: \url{https://jwst-docs.stsci.edu/jwst-observatory-characteristics-and-performance/jwst-pointing-performance/jwst-pointing-accuracy\#gsc.tab=0}, see also \citet{gardner06}}, as target acquisition was not used for these observations.  

\section{Results} \label{sec: results}

\begin{figure*}[t!]
    \centering
    \includegraphics[width=\textwidth]{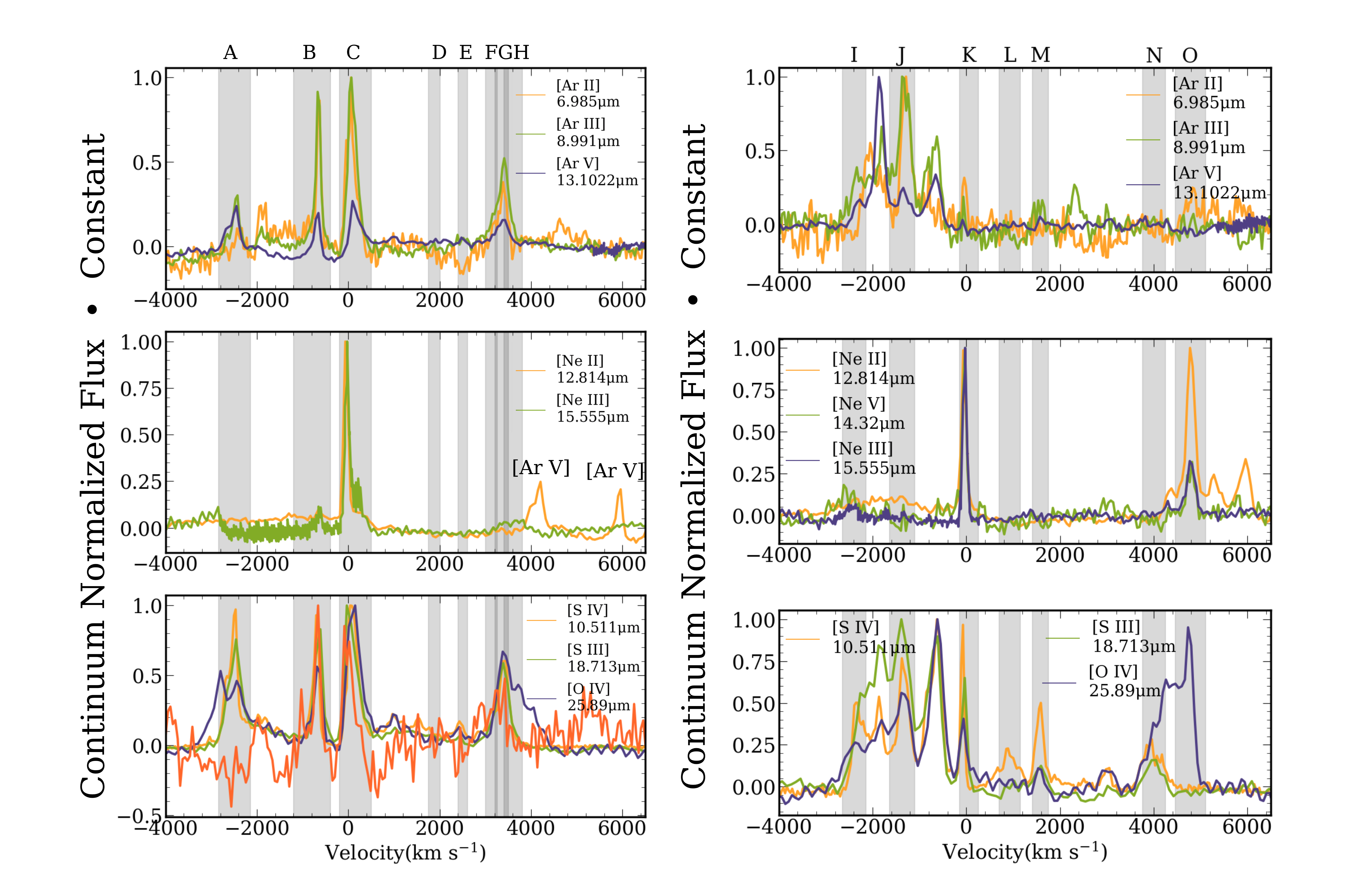}
    \caption{MIRI MRS 1D spectral extractions of P4 (left) and P2 (right). The velocity ranges for each extraction region are shown in gray. Spectra are normalized by a local mean continuum level and are shifted by an arbitrary vertical offset. The letters refer to spatial regions that outline bright filaments.}
    \label{fig:1d extraction}
\end{figure*}

\begin{figure}[t!]
    \centering
    \includegraphics[width=\columnwidth]{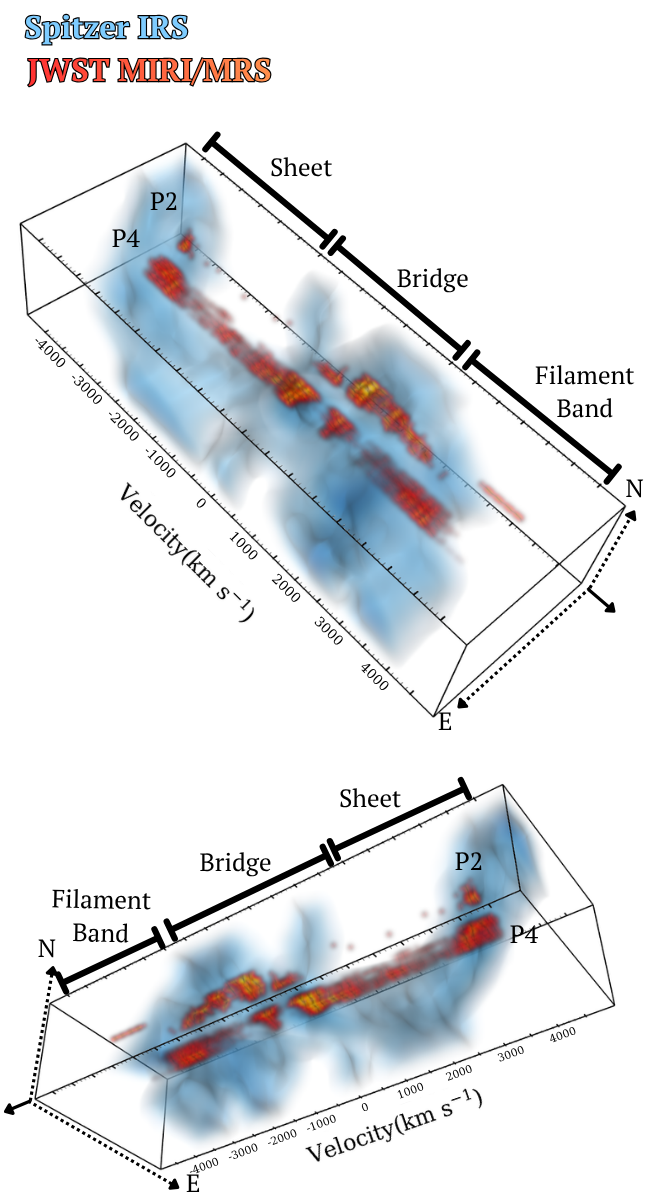}
    \caption{3D reconstruction of \oiv\ emission in the unshocked ejecta of Cas A with Spitzer IRS (blue, \citet{isensee10}) and JWST MIRI/MRS (heatmap) observations. Prominent ejecta structures, the filament band, bridge, and sheet, are identified.}
    \label{fig:sst jwst recon}
\end{figure}

\begin{figure*}[t!]
    \centering
    \includegraphics[width=\textwidth]{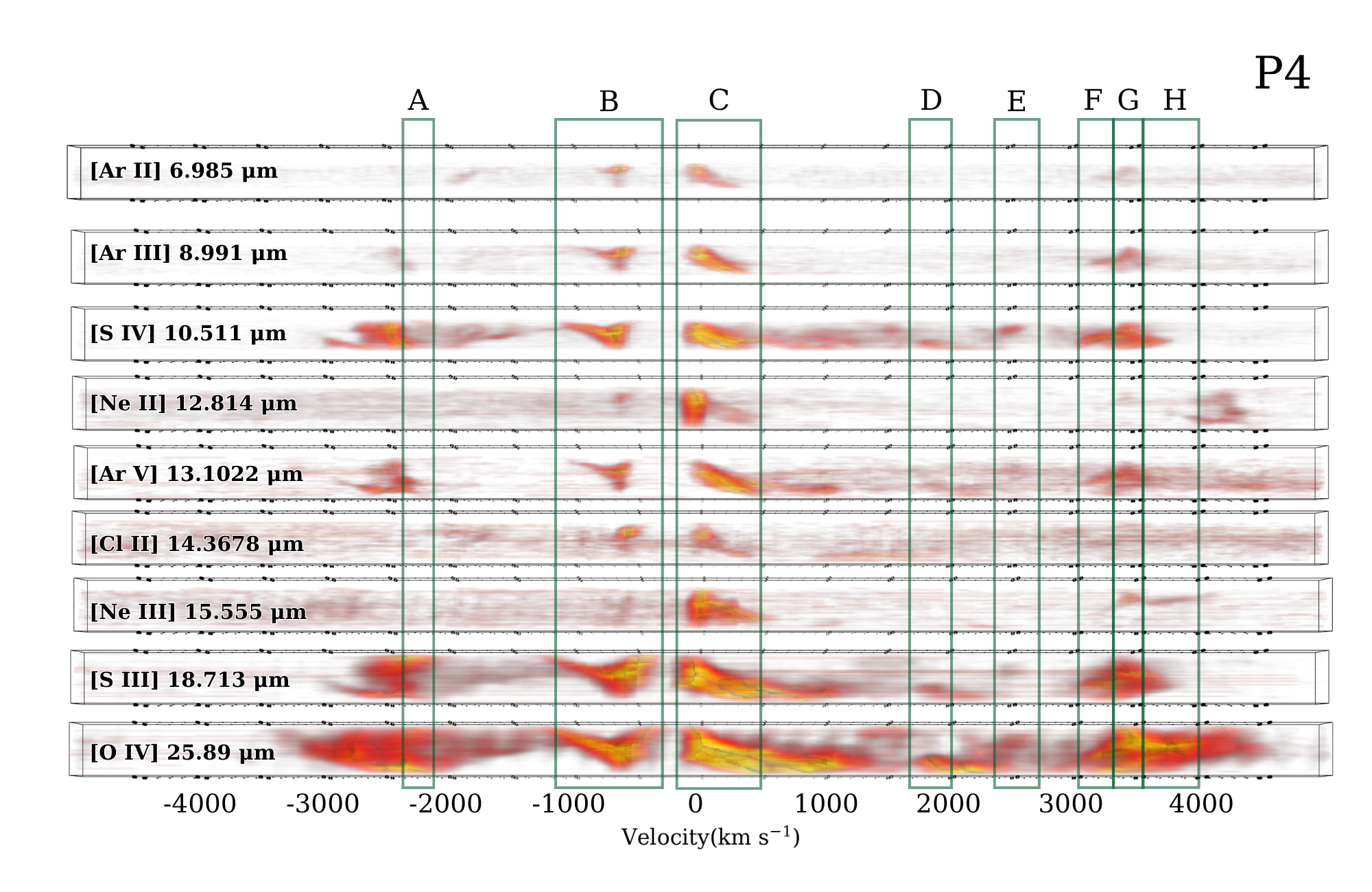}
    \caption{3D representation of P4 in \oiv, \siii, \neiii, \clii, \arv, \neii, \siv, \ariii, and \arii. The spectral range of regions A through H are shown as green boxes.}
    \label{fig:P4 extraction}
\end{figure*}

Each of the two IFU regions, P2 and P4, provide a  pencil beam or ``soda-straw" through the remnant interior along the line of sight. By examining the detailed velocity structure of each emission line, we use these spectra to dissect the 3D variation in density structure and chemical abundances in the unshocked ejecta of the remnant. In order to estimate the variation in densities and chemical abundances within the unshocked ejecta, we first construct a census of emission lines and measure their line fluxes. In this section, we provide line identifications as well as a representative sample of ejecta filaments, each defined by an associated 2D region (labeled A through N) marking its spatial extent on the sky. The regions and their selection criteria are referenced and explained in Sections \ref{sec:3.1} and \ref{3.2}, respectively.

\subsection{Identifying the Emission of the Unshocked Ejecta}\label{sec:3.1}
\begin{figure*}[t!]
    \centering
    \includegraphics[width=\textwidth]{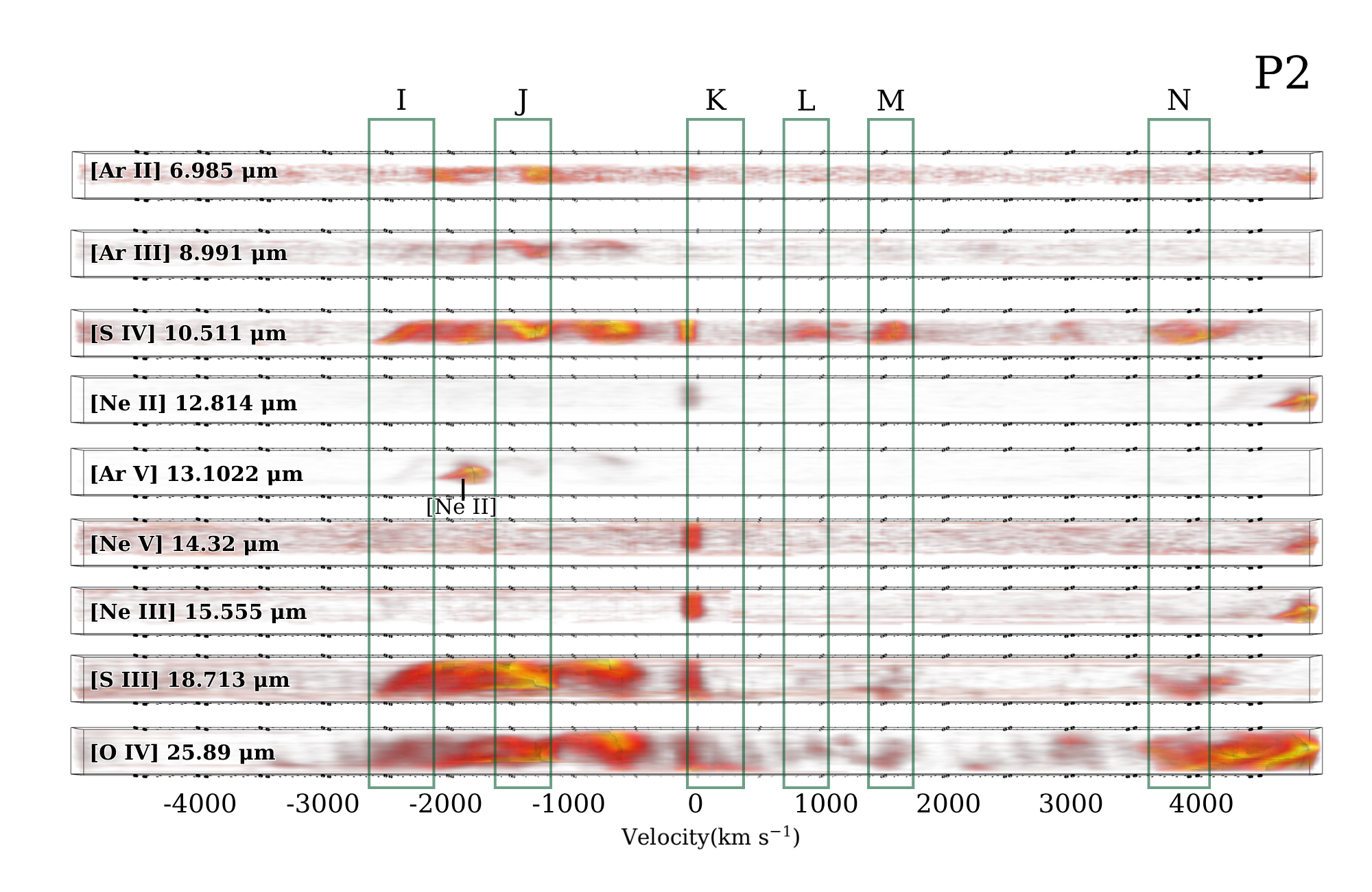}
    \caption{3D representation of P2 in \oiv, \siii, \neiii, \nev, \arv, \neii, \siv, \ariii, and \arii. The spectral range of regions I through N are shown as green boxes.}
    \label{fig:P2 extraction}
\end{figure*}

Here, we inspect 1D spectral extractions and 3D representations of the spectral cubes to identify the emission in the unshocked ejecta. We present the 1D extractions in Figure \ref{fig:1d extraction} and the 3D representations in Figures \ref{fig:sst jwst recon}, \ref{fig:P4 extraction}, and \ref{fig:P2 extraction}. Each 1D spectrum is the average flux extracted across the entire channel's FOV divided by a first order polynomial that was fit, using a least squares regression, to the local ($|v|<6000$\,\kms) continuum.  The gray shaded regions correspond to the range of velocities each filament, identified in the following section, spans, accompanied by the filament labels (e.g. A, B, C). 

We provide interactive 3D reconstructions of various ions to examine the 3D spatial distribution of gas.\footnote{https://danielle-dickinson.github.io/webapp/model} For these reconstructions, we transform all three cube axes into velocity space and assume ballistic motion from the center of expansion. We use a scaling factor of 0.022$^{\prime\prime}$/\kms\citep{delaney10,milisavljevic2013} to transform the spatial direction into velocity from angular distance from the explosion center, such that
\begin{equation}
    v = \frac{r}{S},
\end{equation}
where $v$ is the radial velocity, $r$ is the angular distance, and $S$ is the scale factor. This factor is derived from fitting global ejecta Doppler velocity measurements to a spherical expansion model. This model is a semi-circle of the velocity distribution, which can be described by
\begin{equation}
    \left(\frac{r_p}{S}\right)^2 + (v_D - v_c)^2 = (v_c - v_m)^2,
\end{equation}
 where $r_p$ is the observed projected radius, $v_c$ is the center of the velocity distribution of the shocked ejecta reconstructed in \citet{milisavljevic2013}. $v_D$ is the observed Doppler velocity, and $v_m$ is the minimum velocity at which the semi-circle crosses the velocity axis. We adopt the values found by \citet{milisavljevic2013}: $v_c = 760\pm100$\,\kms, $v_m = -4060\pm200$\,\kms. 
 
 The full reconstructed \oiv\ interior is shown as top-down and bottom-up views in Figure \ref{fig:sst jwst recon}, which includes past Spitzer reconstructions \citep{isensee10,delaney10} and the new JWST data obtained with this program. We did not apply the same CLEAN algorithm \citep{ding99} used in \citet{isensee10}. The three major filament complexes identified in \citet{isensee10}, the filament band, bridge, and sheet, are labeled in Figure \ref{fig:sst jwst recon}. We present 3D representations of the data cubes, shown in Figures \ref{fig:P4 extraction} and \ref{fig:P2 extraction}. For the 3D representations and reconstructions we used interpolated spectral data, where, in the dispersive direction, the resolution is equal to the spatial direction (0.273$^{\prime\prime}$/px, channel 4). 
 
The ten emission lines that we detect in P2 and P4 are listed in Table \ref{tab:lines}, and we use the Atomic Line List for the rest wavelengths and transitions\footnote{\href{https://linelist.pa.uky.edu/newpage/}{https://linelist.pa.uky.edu/newpage/}} \citep{vanhoof18}. These identifications are consistent with those in \citet{laming_temim_2020} however, we additionally identified fainter lines, \ariii, \nev, and \clii, which were not detected by previous \emph{Spitzer} observations \citep{laming_temim_2020}. Other emission lines probing dust and circum/interstellar H$_2$ are present, but we do not list them here (see \citealt{delooze24}). We confirmed these identifications by comparing the extracted 1D spectra as well as the spatial distribution of each ion (Section \ref{3.2}). The spectral lines vary in intensity and by ionization species; while this variation occurs, all ions generally trace common structures across the spatial and dispersive directions.

The emission line profiles of P4 exhibit four distinct peaks centered at velocities of roughly $-2600$\,\kms, $-700$\,\kms, $+50$\,\kms, and $+3700$\,\kms (Figures \ref{fig:1d extraction} and \ref{fig:P4 extraction}). \neii\ and \neiii\ emit strongly at $-$50\,\kms\ (region C), and the field of view at this velocity is filled uniformly with emission $\sim$25 MJy/sr more than the continuum. This emission is likely pre-shock circumstellar material but additional overlaying emission follows the same 3D distribution as the other ejecta-probing ions, suggesting some Ne also probes low-velocity unshocked ejecta. 

The neighboring IFU in P2 is only $\sim15^{\prime\prime}$ away. While most of the same ions are in P4, the filamentary structure in P2 is distinct. Its emission can be characterized by a complex line profile spanning from $-3000$ to $0$\,\kms\ as well as some weaker features at $+1000$\,\kms\ and $+1500$\,\kms\ (Figures \ref{fig:1d extraction} and \ref{fig:P2 extraction}). There is an additional feature at $+5000$\,\kms, strong in S, O, and Ne, that is likely from a filament of shocked ejecta \citep{delooze24}. Again, much of this line profile is strong in Ar, S, and O. Ne emits strongly near 0\,\kms\ and $+5000$ \,\kms\ but is otherwise undetected in P2. 

P2 and P4 show emission features near 14.3\,\um. The line complex in P4 shows two peaks that have the same dispersive separation as peaks B and C in Figure \ref{fig:1d extraction} and \ref{fig:P4 extraction}. If these two peaks are co-located with the other lines in velocity space, the rest wavelength of 0\,\kms\ is roughly 14.36\,\um, corresponding to either \clii\ or \ion{Si}{1}\,$\lambda$\,14.3645\,\um. At this rest wavelength, the emission is morphologically similar to Ar, O, and S lines in the spatial direction as well.  We favor the detection of  \clii, which has a transition of $^3$P$_{2\rightarrow1}$. The \,\ion{Si}{1}\,$\lambda$\,14.3645\,\um\ transition, $3s^23p6d\rightarrow3s^23p(^2\textrm{P}_{3/2})7f$, occurs when the atom is in a high excitation state with sub-shell ionization and is therefore less probable in the cool, unshocked ejecta. Additionally, \clii\ is predicted to emit in the interior ejecta of O-rich SNRs \citep{fransson24,larsson25}. In the case of P2, we find agreement in line profile morphology for a rest wavelength of 14.32\,\um, corresponding to \nev. There is no strong emission of \nev\ in P4, nor is there strong emission of \clii\ in P2.

In 3D, we observe several groupings of bright structures, although there is diffuse, filamentary emission that spans the entire cube. We find agreement between the main structures (the filament band, bridge, and Sheet) identified by \citet{isensee10} in \emph{Spitzer} observations and the \emph{JWST} observations at much higher resolution, see Figure \ref{fig:sst jwst recon}. Each IFU samples a FOV that roughly corresponds to one spaxel in the Spitzer data cube. 

In P4, region A captures the filament band, the large complex of blueshifted ejecta between $-4000$ and $-2000$\kms. The location of P2 along the filament band probes low-density material and is not significantly detected in the spectra. The bridge is the central $\pm\,2000$\,\kms\ of the interior, and the \emph{JWST} data captures two clumps of ejecta in this region, separated by a low-flux gap between $-$500 and $+$50\,\kms. The regions we identify that are consistent with the bridge are B, C, I, J, K, L, and M. On the redshift side of the ejecta, the Sheet-like structure, $<$65\,\kms\ thick, is comprised of a network of smaller ($>$100 AU) filaments and cavities. Regions, D, E, F, G, H, and N probe this Sheet. These regions do not capture the hole observed in \citet{isensee10} due to the positioning of the IFUs. As the sheet is angled away from the center, much of P2 samples low-density and low emitting material, only providing information in the bridge of the ejecta and at high redshifted velocities, where the RS begins to interact with ejecta.

\begin{figure*}[t!]
    \centering
    \includegraphics[width=\textwidth]{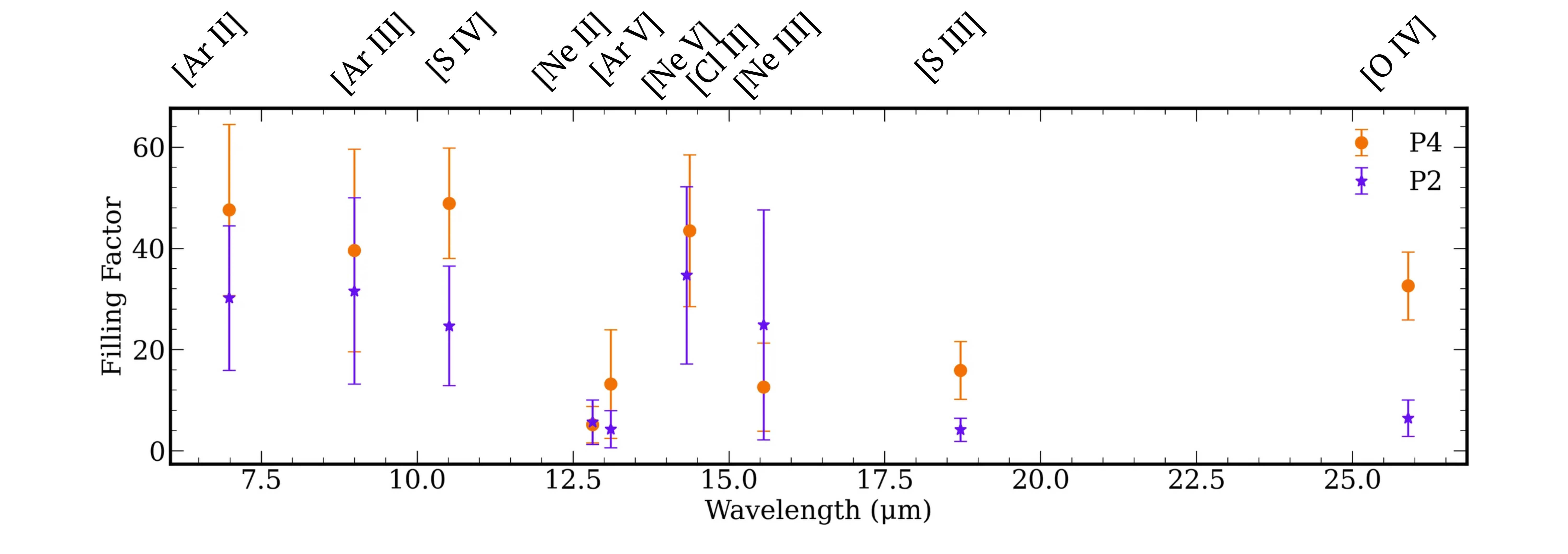}
    \caption{Mean filling factor of each ion in P2 and P4 with a 3$\sigma$ threshold. Errorbars are the 1$\sigma$ standard deviation of mean filling factor across the IFU FOV.}
    \label{fig:jwst ff}
\end{figure*}

Between both IFU positions, we examine filling factor to quantify their differences. Here, we define filling factor as the fraction of flux along a line of sight that exceeds a given threshold. This quantity represents how clumped the densest material in the unshocked ejecta is. We set ion-dependent emission thresholds of 3$\sigma$, where $\sigma$ is the standard deviation of the averaged spectra from the P2 and P4 1D extractions. Thus, these thresholds are common across P2 and P4. The thresholds used for the \oiv\ filling factor measurement in \citet{milisav2024_casa_jwst} were position-specific, so the values here will differ. These measurements are shown in Figure \ref{fig:jwst ff}, where the uncertainty in each point is the standard deviation of a position's filling factor map, demonstrating the range of values in one field of view. The standard deviations are also sensitive to the strength of an emission line, resulting in high error for \arii, \ariii, \nev, \clii, and \neiii. The filling factors for P2 are generally lower than for P4, and all filling factor values vary between roughly 5\% and 60\%. For calculating the filling factors of Ne lines, we do not use velocities $|v|<150\,$\kms, as this velocity region is dominated by pre-shock CSM/ISM.

\begin{figure*}[t!]
    \centering
    \includegraphics[width=\textwidth]{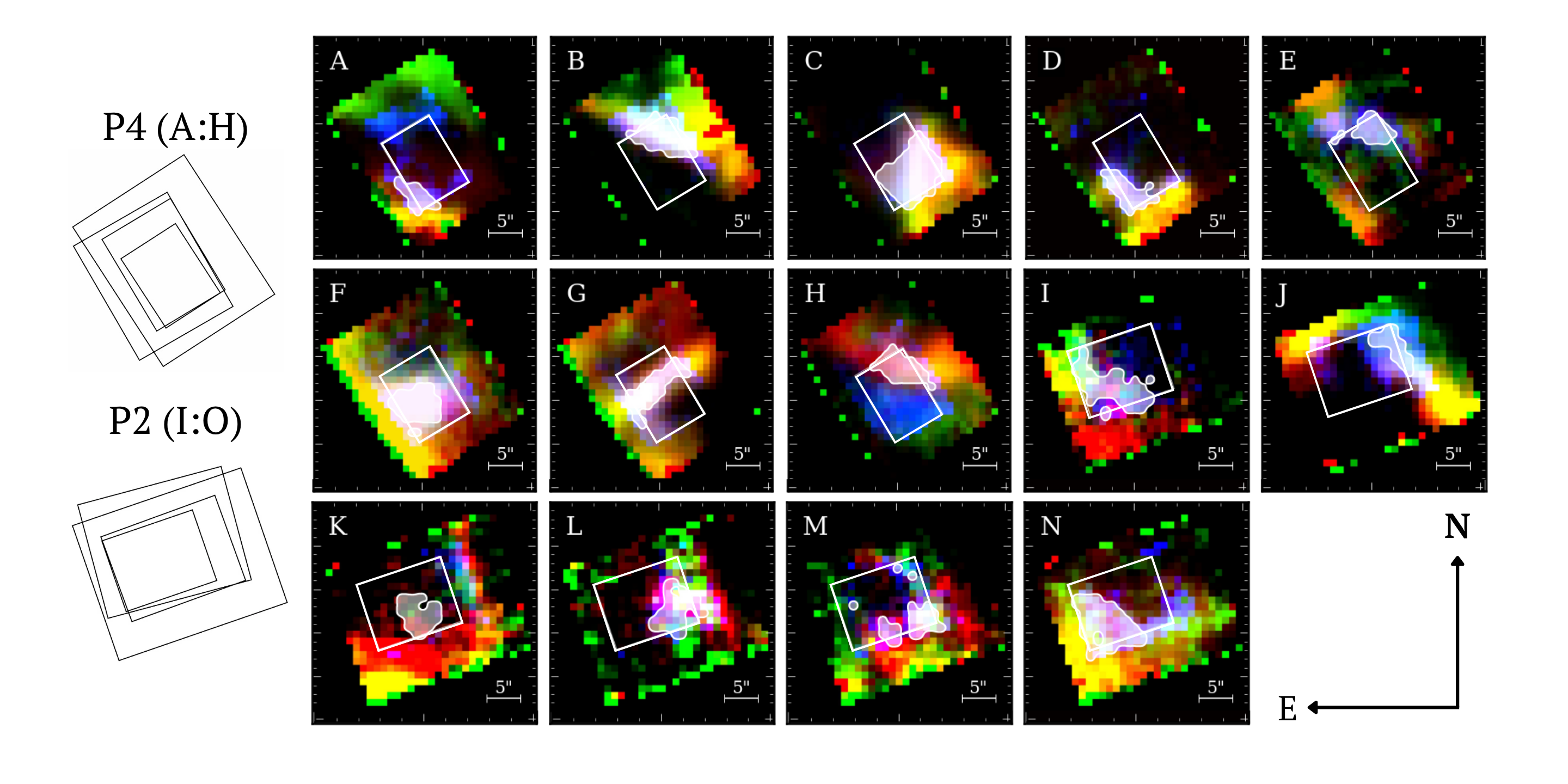}
    \caption{\emph{Left:} IFU footprints of each channel in positions 4 and 2. \emph{Right:} RGB (Red: \oiv, Green: \siii, Blue: \siv), narrow-band images of each identified filament. Each narrow band image is the mean flux of each spaxel between $v_{min}$ and $v_{max}$ in Tables \ref{tab: lineflux P4} and \ref{tab: lineflux P2}. Channel 1 and the extraction regions are outlined in white. }
    \label{fig masks}
\end{figure*}

\subsection{Characterizing Properties of the Unshocked Ejecta}\label{3.2}

We selected eight filaments (A$-$H) from P4 and six filaments (I$-$N) from P2. RGB images of these filaments are shown in Figure \ref{fig masks}. Boundaries of filaments were selected by scrubbing through each IFU channel at 50\,\kms\ velocity slice intervals and identifying extended emission features that spanned multiple slices. We selected the brightest filaments and documented the velocities at which the structure began and ended spectrally, denoting these velocities as $v_{min}$ and $v_{max}$. Each filament is also parameterized by a measurement velocity, $v_\textrm{meas.}$. The measurement velocity is the velocity where the line feature is brightest, which is common within $\pm200$\,\kms\ across multiple ions in the same structure. These three values can be found in the Appendix in Tables \ref{tab: lineflux P4} and \ref{tab: lineflux P2} along with ion-dependent line fluxes for each region.

This collection spans the entire velocity range (-3000 to 4000 km/s) of unshocked ejecta and forms a sample representative of the major bright structures present in the interior. Each component of the RGB images in Figure \ref{fig masks} is a narrowband image of \oiv\ (red), \siii\ (green), \siv\ (blue) summed over $v_{min}$ and $v_{max}$. The left-hand side of Figure \ref{fig masks} also shows the relative FOV of each IFU channel in P4 and P2, where channel 1 is the smallest, and channel 4 is the largest on the sky. To set the extraction regions, we selected all emission over 1$\sigma$ in the \oiv\ and \siii\ images and cropped it to the footprint of channel 1 (shown as white boxes). Regions A through H correspond to P4 and are ordered by ascending $v_\textrm{meas}$. The same is true for regions I through N, which correspond to P2. Extraction regions are also outlined/filled in with white.

Next, we extracted 1D spectra by taking the mean of all spaxels in each region mask. We fit a first degree polynomial to the local continuum and subtracted this from the spectrum; thus, the line flux measurement was performed using $\texttt{specutils.analysis.line\_flux}$ with a continuum level of 0 MJy/sr. The bounds for the line flux measurements were $v_{min}$ and $v_{max}$. Line flux measurements are presented in Tables \ref{tab: lineflux P4} and \ref{tab: lineflux P2}.

\subsection{Fixed Slit Line Identification and Kinematic Characterization}

\begin{figure*}[t!]
    \centering
    \includegraphics[width=\textwidth]{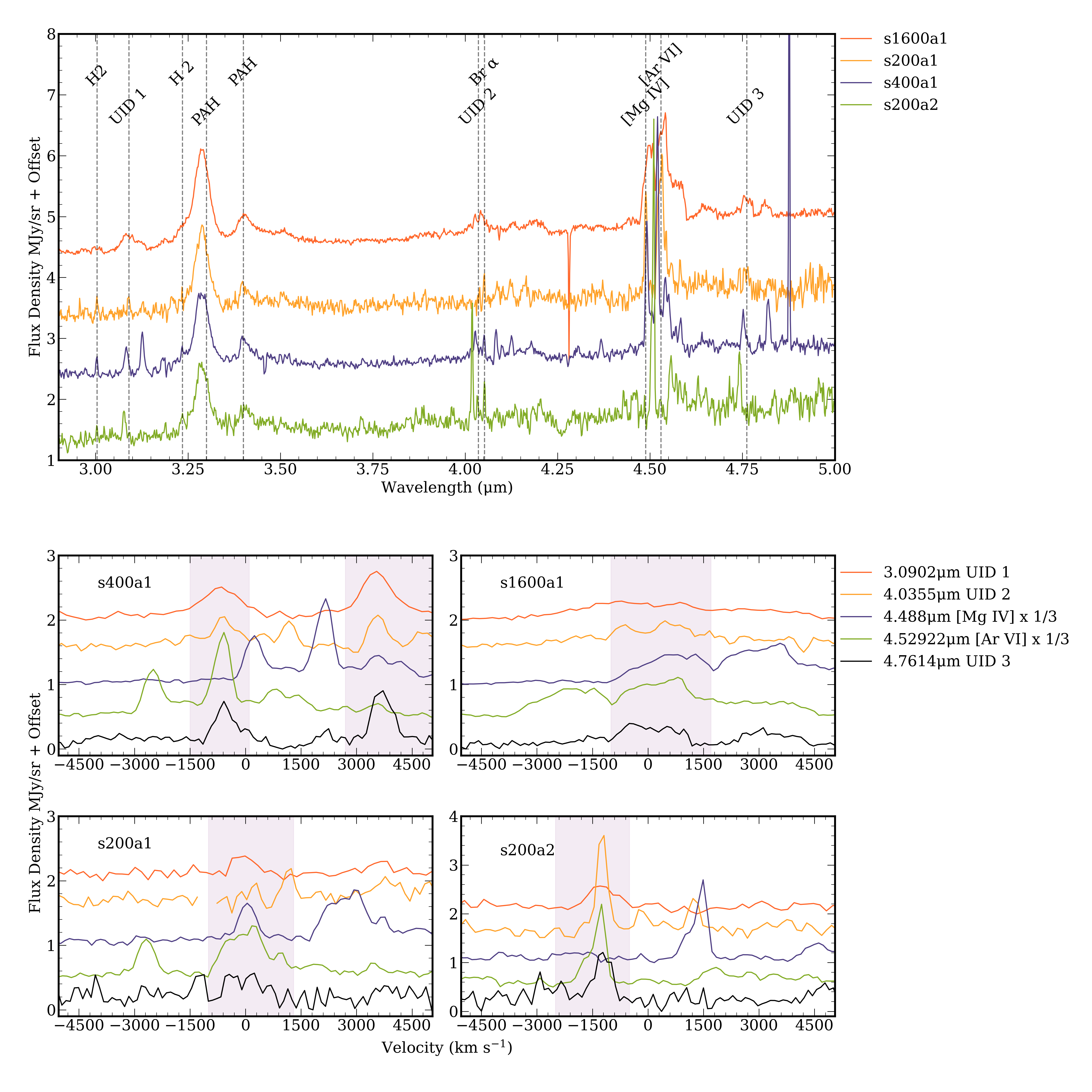}
    \caption{\emph{Top:} NIRSpec spectroscopy for all four on-target slits. Known lines are identified with vertical dashed lines. \emph{Bottom:} Enlargements of UID 1, UID 2, \mgiv, \arvi, and UID 3 for each slit. Spectral ranges from which we extract line fluxes are highlighted in purple.}
    \label{fig:fs}
\end{figure*}

The four FS spectra of the remnant interior between 3-5\,\um\ contain 10 emission lines, which sample the IE and line of sight ISM/CSM. NIRSpec FS spectroscopy is shown in the top panel of Figure \ref{fig:fs}. The 10 identified emission lines are denoted with vertical dashed lines and listed in Table \ref{tab: fs line id}. The bottom panel shows the IE-tracing lines in each slit. The purple shaded region corresponds to the spectral domain over which we extract line fluxes for each ion. Lines appear broader in the s1600a1 because the 1.6$^{\prime\prime}$ slit samples a larger area of ejecta versus the 0.2$^{\prime\prime}$ s200a1 and s200a2 slits. We observe more variation in ejecta filament dynamics which therefore contributes to emission from a larger velocity domain, apparently broadening lines.

We detect two Aromatic and Aliphatic Polycyclic Aromatic Hydrocarbons (PAH) features near 3.3 and 3.4\um\ as well as two H$_2$ features, 3.0038\,\um\ and 3.2349\,\um\, \citep{turner77,dabrowski84}. Across slits, the H$_2$ emission features are present at rest wavelengths and are likely emitted from foreground ISM. These lines are also weakly present in the s200b1 slit that does not sample Cas A-related emission.

We find five emission lines with common peak wavelength/velocity shifts in each slit, including \mgiv\ and \arvi. These two lines should trace the unshocked ejecta, and their emission line profiles should reflect the kinematics of the emitting gas. As the slits sample different columns of unshocked ejecta, the line profiles will shift, since filament kinematics vary between lines of sight. First, we use \mgiv\ and \arvi\ as anchors to measure ejecta velocities in each slit. These velocities are listed in Table \ref{tab: FS fluxes}. An important note is that the \mgiv\ and \arvi\ lines are close in wavelength, so they blend, forming complex line profiles near $\sim4.5$\,\um. 

\begin{deluxetable}{ccc}[]
\linespread{1.0}
\setlength{\tabcolsep}{7pt} 
\tablecaption{Fixed Slit Line Identification}
\tablecolumns{1}
\label{tab: fs line id}
\tablehead{Assumed Ion & Rest Wavelength & Source \\ & ($\mu$m) &}
\startdata
        H$_2$ 1-0 O(4) & 3.0039 & ISM\\
        UID 1 & 3.0902 & IE\\
        H$_2$  1-0 O(5)& 3.2350 & ISM\\
        PAH & 3.3 & ISM or CSM\\
        PAH & 3.4 & ISM or CSM \\
        UID 2 & 4.0355 & IE \\
        Br$\alpha$ & 4.0522 & ISM\\
        $[$\ion{Mg}{4}$]$ & 4.488 & IE\\
        $[$\ion{Ar}{6}$]$ & 4.5295 & IE\\
        UID 3 & 4.7614 & IE\\
\enddata
\end{deluxetable}

For s200a1 and s1600a1, the profiles were singly-peaked in \mgiv\ and \arvi, thus providing central wavelengths and ejecta velocities, $189\pm3.5$\,\kms\ and $716\pm206$\,\kms. The ejecta velocity in these slits are the average of the \mgiv\ and \arvi\  centroids. The uncertainty is the halved difference of the two centroids. In s200a1, we find an artifact in the 2D spectrum at 4.021\,\um, and we remove the emission profile it creates in Figure \ref{fig:fs} (bottom left panel). In the s200a2 slit, there is no \mgiv\ emission, so the calculated ejecta velocity from \arvi\ is $-1232\pm400$\,\kms, where the uncertainty is the full-width at half maximum of the emission line. The emission line profile in the last slit, s400a1, was triply-peaked. We claim the peaks to be \mgiv\ at 267\,\kms, \arvi\ at $-610$\,\kms, and \mgiv\ at $3475$\,\kms. In velocity space the \arvi\ line at $-610$\,\kms\ and \arvi\ and \mgiv\ lines at $3475$\,\kms\ are consistent with other ejecta-tracing lines, leading us to adopt a two-velocity ejecta component in this slit. The \mgiv\ line at 267\,\kms\  may be due to either a line misidentification or change in gas properties.

\begin{figure*}[t!]
    \centering
    \includegraphics[width=\linewidth]{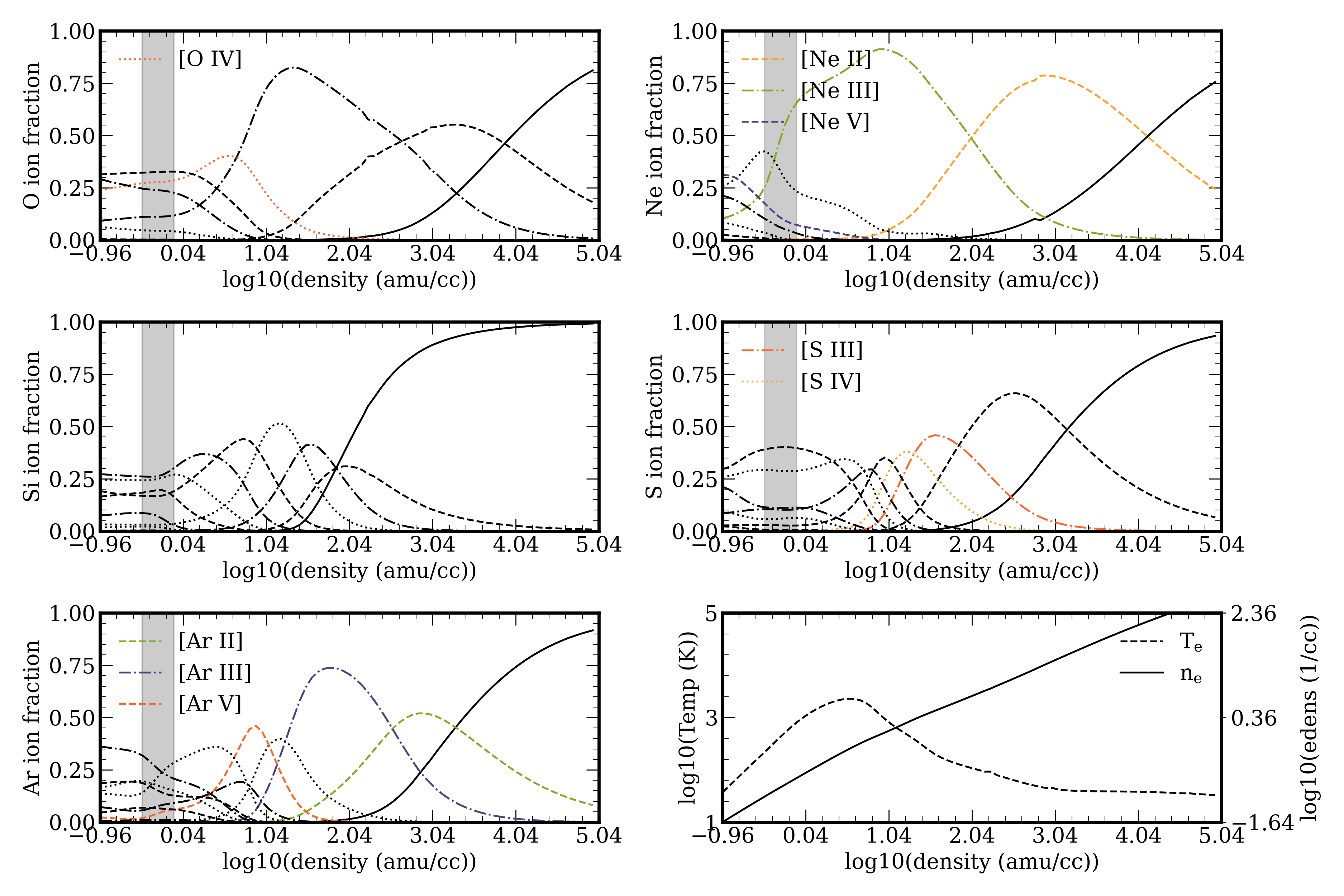}
    \caption{Ionization balances for O, Si, Ar (left panel) and Ne and S (right panel) together with the electron temperature and density for Cas A unshocked ejecta as a function of ejecta density, which are broadly similar to balances presented in \citet{laming_temim_2020}. Diagnostic lines, listed in Table \ref{tab:lines}, are colorful, and the others are black. The average density for 0.3 M$_{\sun}$ unshocked ejecta is 0.6 amu cc$^{-1}$, indicated by the gray rectangle that spans 0.6\,$\pm\,0.25$ amu cc$^{-1}$.}
    \label{fig:ionization}
\end{figure*}

After determining ejecta velocities from \mgiv\ and \arvi, we calculated the rest wavelength of the three unidentified lines as if they were emitted from the unshocked ejecta. The implied rest wavelengths converge to three values: 3.0902\,\um, 4.0355\,\um, and 4.7614\,\um, with uncertainties of $\sim1\%$. We refer to these three lines in Table \ref{tab: fs line id} as Unidentified (UID) lines 1, 2, and 3, respectively. We were unable to claim a confident identification of these lines, but potential values include \ion{Ar}{2}\,$\lambda\,3.0902$\,\um, [\ion{Sc}{8}]\,$\lambda\,3.0904$\,\um, \ion{He}{2}\,$\lambda\,3.0917$\,\um, [\ion{Sc}{2}]\,$\lambda\,4.0433$\,\um, and \ion{He}{2}\,$\lambda\,4.7635$\,\um. We find the 3.0902\,\um\ and 4.0355\,\um\ lines to be similar to the unidentified lines observed in a Southern IFU position, which probes shocked ejecta, at 3.09024\,\um\ and 4.0570\,\um\,\citep{rho24}.

We perform line flux measurements on these ejecta components and present our measurements in Table \ref{tab: FS fluxes} in the Appendix. These line flux measurements were obtained with the same procedure described in Section \ref{3.2}. Slits s1600a1 and s400a1 show strong \arvi\ emission. In particular, s400a1 shows \arvi\ features coincident in velocity-space with the B filament seen in Ar, O, and S in MIRI/MRS P4. 
\\

\section{Discussion} \label{sec: disc}

We have identified and characterized 15 ejecta-probing emission lines across the near- and mid-IR in the observations via close inspection of 1D spectra and 3D reconstructions of the unshocked ejecta. Following precise line flux measurements, we now turn our attention to constraining the chemical abundances of the interior ejecta. We also compare our results with predictions by a 3D hydrodynamical simulation of a Cas A-like explosion and discuss the plausibility of a shell merger in the progenitor, shortly before explosion. Finally, we investigate an interesting feature surrounding the CCO.

\begin{deluxetable*}{lllllll|llll}[t!]
\linespread{1.3}
\setlength{\tabcolsep}{7pt}
\tablecaption{Implied Mass Abundance Ratios \label{tab:masses}}
\tablecolumns{11}
\tablehead{
\multicolumn{1}{c}{} & \multicolumn{6}{c}{O-rich} & \multicolumn{4}{c}{Si/S/Ar-rich} \\
\cline{2-7} \cline{8-11}
&${\left[\rm{Ar~V}\right]\over\left[\rm{O~IV}\right]}$&${\left[\rm{Ar~III}\right]\over\left[\rm{O~IV}\right]}$
          &${\left[\rm{Ne~III}\right]\over\left[\rm{O~IV}\right]}$&${\left[\rm{S~IV}\right]\over\left[\rm{O~IV}\right]}$
          &${\left[\rm{Ne~II}\right]\over\left[\rm{Ar~II}\right]}$&${\left[\rm{S~IV}\right]\over\left[\rm{Ar~III}\right]}$
          &${\left[\rm{Ar~V}\right]\over\left[\rm{O~IV}\right]}$&${\left[\rm{Ne~II}\right]\over\left[\rm{S~III}\right]}$
          &${\left[\rm{Ar~III}\right]\over\left[\rm{S~III}\right]}$&${\left[\rm{Ne~III}\right]\over\left[\rm{Ar~V}\right]}$}

\startdata
Input &  0.0125& 0.0125& 0.0212& 0.0526& 17.0& 4.2& 0.79& 1.1& 0.4& 2.78\\\hline
A& 0.009& 0.6& \nodata & 0.36& \nodata & 0.59& 0.004& \nodata & 0.14& \nodata \\
B& 0.01& 3.8& \nodata & 0.37& 0.3& 0.1&    0.004& 0.5& 0.4& \nodata \\      
C& 0.001& 2.2& 0.05& 0.26& 2.2& 0.12& 0.003& 2.3& 0.34& 11    \\
D& \nodata & \nodata & \nodata &  0.4& \nodata & \nodata & \nodata & \nodata & \nodata & \nodata \\
E& \nodata & \nodata & \nodata & 0.7& \nodata & \nodata & \nodata & \nodata & \nodata & \nodata \\
F& \nodata & 1.8& \nodata & 0.4& \nodata & 0.23& \nodata & \nodata & 0.3& \nodata \\
G& 0.006& 2.5& 0.01& 0.3& \nodata & 0.12& 0.004& \nodata & 0.4& 2.7\\
H& \nodata & 1.1& \nodata & 0.1& \nodata & 0.09& \nodata & \nodata & 0.5& \nodata \\
I& \nodata & 2.2& \nodata & 0.6& \nodata & 0.3& \nodata & \nodata & 0.25& \nodata \\
J& \nodata & 4.1& \nodata & 0.4& \nodata & 0.1& \nodata & \nodata & 0.35& \nodata \\
K& \nodata & \nodata & 0.4& \nodata & 16.5& \nodata & \nodata & 24& \nodata & \nodata \\
L& \nodata & \nodata & \nodata & 1.3& \nodata & \nodata & \nodata & \nodata & \nodata & \nodata \\
M& \nodata & 3.9& \nodata & 31.3& \nodata & 0.3& \nodata & \nodata & 0.6& \nodata \\
N& \nodata & \nodata & \nodata & 0.2& \nodata & \nodata & \nodata & \nodata & \nodata & \nodata \\
\enddata
\end{deluxetable*}
\subsection{Unshocked Ejecta Abundances}

In order to further understand the variation of chemical abundances in the unshocked ejecta of Cas A, 
we adapt the method presented in \citet{laming_temim_2020}. This photoionization-recombination (PR) 
model calculates the ionization state of the unshocked ejecta. The IE are optically thin and the 
ionization/recombination rates may be treated in PR equilibrium. The source of ionizing radiation 
is the UV to X-rays from forward- and reverse- shocked plasma. We expect PR equilibrium to be a good approximation 
for an SNR like Cas A expanding into a remnant stellar wind, unlike in the case of SN 1006 modeled by 
\citet{laming26}. In the wind case, a large fraction of the ejecta goes through 
the reverse shock very early in the SNR evolution, so the shocked ejecta emission measure 
$\propto\left(1-Q_{ej}\right)^2/R_f^3$, where $Q_{ej}$ is the mass coordinates of ejecta encountering the 
reverse shock, and $R_f$ is the forward shock radius. At SNR age 25 years, $Q_{ej}= 0.2$, and 200 years
$Q_{ej}= 0.1$, so taking $\left(1-Q_{ej}\right)$ approximately constant, emission measure $\propto 1/R_f^3$ 
and photoionization rates $\propto 1/R_f^5 \propto t^{-10/3}$ for $R_f\propto t^{2/3}$ in the Sedov-Taylor
phase. This is a very similar time dependence to the recombination rates which depend on the density in the 
unshocked ejecta, and so are $\propto t^{-3}$. Thus the ionization balance established early in the remnant 
evolution will remain essentially unchanged to the present day.

The electron temperature is established by seeking the equilibrium between heating by photoelectrons and cooling
by adiabatic expansion and radiation. We present the ionization balance resulting from two different compositions.
One has O: Ne: Si: S: Ar = 0.7: 0.15: 0.10: 0.04: 0.01 by mass, roughly a solar composition for element O and
above, while the other has O: Ne: Si: S: Ar = 0.10: 0.22: 0.40: 0.20: 0.08. The ionization balances for the Si/S/Ar-rich composition as a function of density are shown in Figure \ref{fig:ionization}. The higher concentration in heavier
elements makes this second composition much less thermally unstable, which occurs for two reasons.
The first is that for a given mass, radiative loss rates going as the square of the density, while all other 
rates go simply as the density, are higher relative to heating rates for O-dominated composition. 
The second is that beyond Si$^+$, the ions
Si$^{2+}$ - Si$^{4+}$ (Mg-like to Ne-like) have no fine structure in their ground terms, and so these ions
are ineffective in the radiative cooling.

Element masses implied by each composition derived from observed line intensities are given in Tables \ref{tab: lineflux P4} and \ref{tab: lineflux P2}. 
We calculate the electron impact excitation rate at the temperature coming from the PR equilibrium and effective
collision strengths collected in \citealt{laming_temim_2020} and use Equation 6 therein modified for the different
fields of view for the different wavelength ranges within the MIRI-MRS IFU. In general, 
the O-rich composition yields higher ejecta masses, because the thermal instability reduces the predicted
intensities. We                                       halt the cooling at $T=10$K, where processes omitted from the model such as molecular formation would be expected to set in. In P4, assuming O-rich composition, the [\ion{S}{3}] 18.713 $\mu$m intensities alone imply 0.1 M$_{\sun}$ 
of Si, while [\ion{Ar}{3}] 8.991 $\mu$m implies 0.03 M$_{\sun}$ of Ar and [\ion{O}{4}] 25.89 $\mu$m 0.02 M$_{\sun}$ of O.
These masses are too large to be accommodated within the likely parameters of Cas A. 
On the other hand, the Si/S/Ar rich composition yields 0.002 M$_{\sun}$ of S, 0.0006 M$_{\sun}$ of Ar, and 0.007 M$_{\sun}$ of O. 
The various abundance ratios for each composition are evaluated in Table \ref{tab:masses}. We note that simply taking the ratios of the masses inferred above is not sufficient in determining true element abundance ratios, because these ratios refer to ejecta formed at different  densities. We also note that we calculate the ion mass assuming that all the emission comes from the density at which the theoretical emission from each ion is maximized, and then we look for line intensity ratios coming from the same or from very similar densities.

The O-rich composition in Table \ref{tab:masses} reproduces the Ar/O ratio. This might be fortuitous because the [\ion{O}{4}] ionization fractionation extends to lower densities than the [\ion{Ar}{5}] does, even though they peak at about the same density. Other abundance ratios for O-rich composition, however, are much less in agreement with observations;
[\ion{Ne}{3}]/[\ion{O}{4}], [\ion{Ne}{2}]/[\ion{Ar}{2}] and [\ion{S}{4}]/[\ion{Ar}{3}] are too low compared to 
solar values, while [\ion{S}{4}]/[\ion{O}{4}] is too high. If we accordingly decrease Ne, and increase Si, S, and 
Ar the right hand four ratios in Table \ref{tab:masses} result. Here, [\ion{Ar}{5}]/[\ion{O}{4}] is still too low, but the other ratios are in reasonable agreement with measured line profile flux ratios. While it is possible that the [\ion{Ar}{5}]/[\ion{O}{4}] ratios
indicate O-rich ejecta plasma at the lower densities, the absence of thermal instability with the Si/S/Ar rich
composition clearly favors this scenario at higher densities. This matches the conclusion of 
\citet{laming_temim_2020}.

This Si/S/Ar-rich composition could be the result of a shell merger in the day before explosion. Shell mergers can enhance abundances of Si, S, Ar, and Ca while lowering abundances of Ne and Mg, as shown by 3D simulations \citep{yadav20}. Several other lines of evidence support a shell merger in Cas A's progenitor. Odd-Z elements: P, Cl, and K, were detected in Cas A \citep{xrism26}, which can be formed as C is entrained into the O shell \citep{ritter18}. Second, inhomogeneous mixing of Ne- and Si-rich material in the ejecta of Cas A is consistent with multidimensional shell merger models \citep{sato25}. Finally, JWST analysis of dust emission in Cas A finds that RS-shocked Ar-rich ejecta is dominated by SiO$_2$ grains and Ne-rich ejecta is dominated by CO dust \citep{Temim2026}. The dust and gas properties inferred are reproduced by 1D explosion nucleosynthesis models \citep{boccioli26}, where the progenitor underwent a C-O shell merger prior to core-collapse. The shell merger models produce both Ar-rich ejecta zones dominated by SiO$_2$ dust and zones more abundant in Ne that are dominated by CO dust.

In summary, we derive the chemical abundances of the unshocked ejecta by combining line flux ratios, explained in Section \ref{3.2}, and photoionization balance models for a variety of trial chemical abundances. We favor a Si/S/Ar-rich composition, as it is more thermally stable than the O-rich abundance that is also consistent with our measurements. A Si/S/Ar-rich composition is consistent with the nucleosynthetic yields predicted by a shell merger occurring in the progenitor prior to collapse. We note that the pencil beams P2 and P4 sample only a small fraction of the remnant interior and may not be representative of the unshocked ejecta as a whole. Observations at additional positions would help constrain the extent of chemical abundance variations.

\subsection{Comparison with Neutrino-Driven Explosion Models}\label{section: models}

Three-dimensional hydrodynamical (HD) models that connect the neutrino-driven SN explosion to the subsequent evolution of the remnant provide a framework for testing whether the morphology and kinematics of the unshocked ejecta observed can be understood as a fossil record of the explosion. Here, we compare our observations with the model of \citet{orlando25}, which follows the evolution of a SN IIb from shortly after core collapse to an age of $\approx 350$ yr. The model adopts a 15 \Msun\ progenitor \citep{ww95} with a reduced hydrogen envelope (0.3 \Msun) and includes the effects of radioactive decay (model W15-2-cw-IIb; \citealt{wong17}). At the present age of Cas A, the simulation resolves the unshocked ejecta at a spatial scale of $\approx 0.002$ pc. The nuclear reaction network includes 11 species, but here, we focus on $^{16}$O.

The \citet{orlando25} model produces a web-like network of ejecta filaments through the combined action of neutrino-heated bubbles generated shortly after core collapse, HD instabilities developing as the explosion propagates through the stellar interior, and the subsequent evolution of the radioactive $^{56}$Ni-rich ejecta. The resulting morphology is qualitatively similar to the filamentary network revealed by \emph{JWST}, demonstrating that a neutrino-driven explosion can naturally generate chemically structured, filamentary ejecta. The model also produces an interconnected network of O-rich structures, although these structures are less complex and contain less fine-scale structure than those observed, most likely due to limitations in the spatial resolution reached by the simulation (see \citealt{orlando25} for a discussion).

\begin{figure}
    \centering
    \includegraphics[width=\columnwidth]{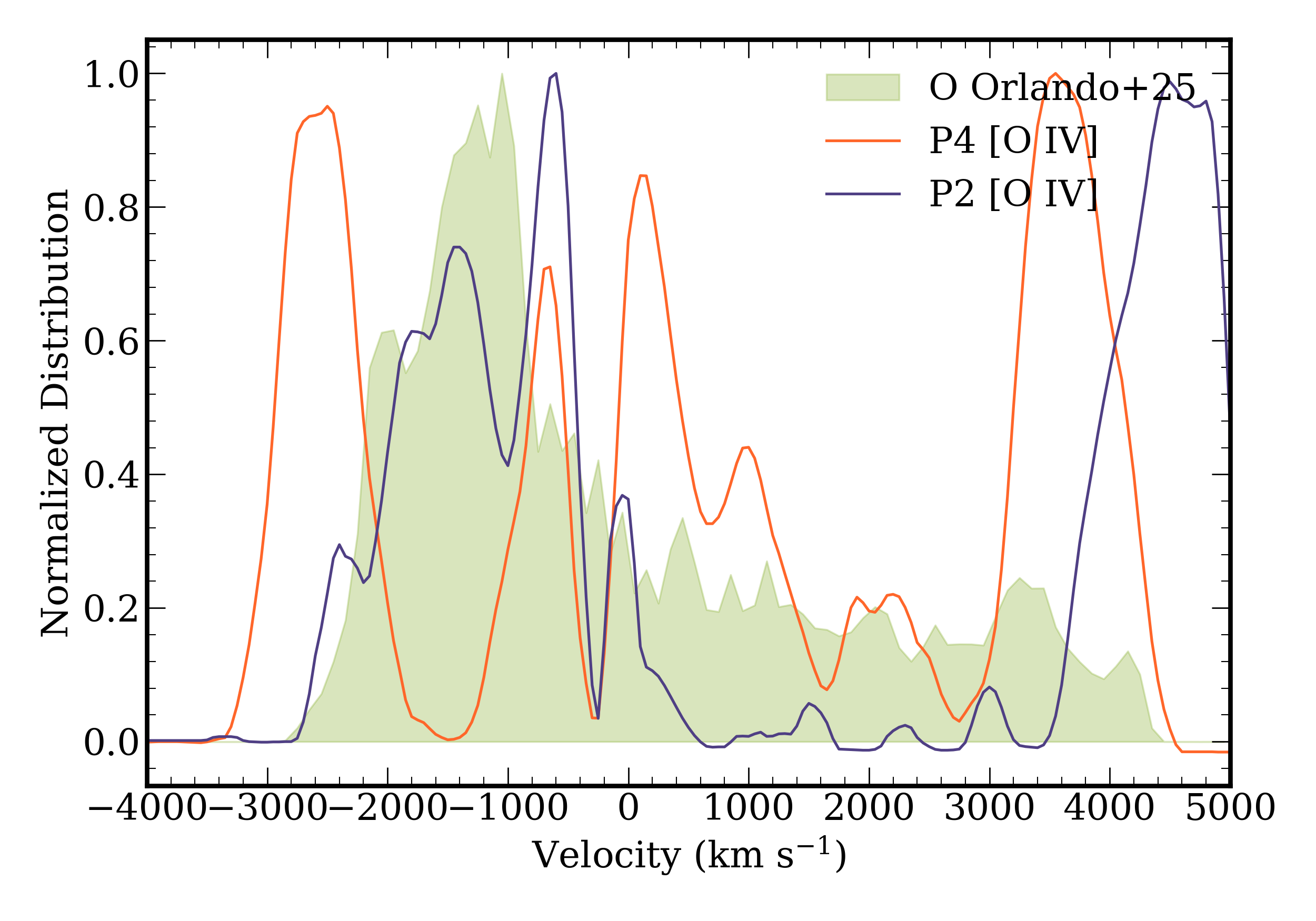}
    \caption{Normalized distribution of filling factor from P4 and P2 in orange and purple and the model with a threshold of $f_{th}=1\%$ shown in shaded green.}
    \label{fig:model vs jwst ff}
\end{figure}

Here, we provide a detailed comparison between the model prediction and the unshocked ejecta distribution. An important consideration for this analysis is that the observational and numerical distributions are not derived using equivalent spatial sampling. The JWST/MIRI-MRS analysis presented here is based primarily on the two centrally located IFU pointings, P2 and P4, which probe relatively small box-like volumes along specific lines of sight rather than the global distribution of unshocked ejecta. In contrast, \citet{orlando25} derive their O-rich velocity and filling-factor distributions from the simulated unshocked ejecta as a whole. Therefore, the observations instead measure local contrasts in O density rather than the global distribution. This difference needs to be taken into account when interpreting the comparison between the observed and simulated velocity distributions.

The densest O-rich structures in the simulation ($\sim 10^{-23}\, \textrm{g\,cm}^{-3}$) form predominantly in a shell surrounding the Fe-rich ejecta, whereas the \emph{JWST} IFU observations show O-rich filaments extending throughout the interior. This difference should not, however, be interpreted as evidence that the model lacks O-rich material in the inner ejecta. \citet{orlando25} find O-rich material throughout the innermost region (see Fig. 7 in \citealt{orlando25}), where it is mixed with Fe-rich and other heavy-element ejecta, but the density of this inner O-rich component is 1-2 orders of magnitude lower than that of the prominent outer filaments. Consequently, the inner O-rich structures are less prominent in a density-selected representation of the simulation. This distinction is particularly relevant because the \emph{JWST} observations trace emission rather than density directly. The emissivity of an ejecta filament depends on its density, but also on its chemical composition, temperature, ionization state, and excitation conditions. We do not perform a detailed radiative-transfer calculation when comparing the observations with the HD model; instead, density provides the baseline for the morphological comparison.

We next quantify this comparison by analyzing the O filling factor distributions in the observations from Section \ref{sec:3.1} and the model. Figure \ref{fig:model vs jwst ff} shows a spectral view of filling factor, where the pixels are counted per wavelength slice versus along the line of sight. We then normalize this distribution for comparison. Both normalized distributions are shown as well as the distribution from the model with a threshold of $1\%\,\rho_{\textrm{max}}$, where $\rho_{\textrm{max}}$ is the maximum O density within the entire unshocked volume. The \emph{JWST} observations show multi-peaked distributions over a broad range of velocities in both P2 and P4, with the brightest filaments tending to occur between approximately $-$1000 and $+$1000\,\kms. \citet{orlando25} predict O-rich ejecta over a nearly continuous velocity interval extending from approximately -2500 to +4500\,\kms, with a prominent peak near -1300\,\kms\ and an asymmetry between the approaching and receding sides. 

This difference, however, does not necessarily indicate a discrepancy between the model and the observations. The P2 and P4 measurements are intrinsically emission-weighted and spatially selective, whereas the model distribution is based on the volume distribution of O-rich material. A dense filament occupying only a small fraction of the total ejecta volume can contribute disproportionately to the emission measured within a particular IFU footprint, while making only a modest contribution to the global velocity distribution of the model. The observations show comparable emissive contributions from P2 and P4 across a broad velocity range, suggesting that relatively dense, emissive structures are not confined to a single peculiar line of sight but may extend throughout the remnant interior. Conversely, the global model distribution includes lower-density O-rich material that may not contribute significantly to the observed emission. In the \citet{orlando25} simulation, lowering the threshold used to identify O-rich ejecta from 10\% to 1\% and 0.1\% of the maximum O density ($\rho_{\textrm{max}}$) substantially increases the filling factor of O-rich material in the interior. Thus, the model contains O-rich ejecta throughout much of the inner remnant, although much of this material is at lower density than the outer filamentary structures. 

Nevertheless, the observations cannot yet establish the global volume filling factor or velocity distribution of the inner O-rich ejecta because only two small IFU regions are used for the detailed spectroscopic comparison. A larger number of independent sightlines will be required to determine whether the structures detected in P2 and P4 are representative of the inner ejecta as a whole.

\begin{figure*}[t!]
    \centering
    \includegraphics[width=\textwidth]{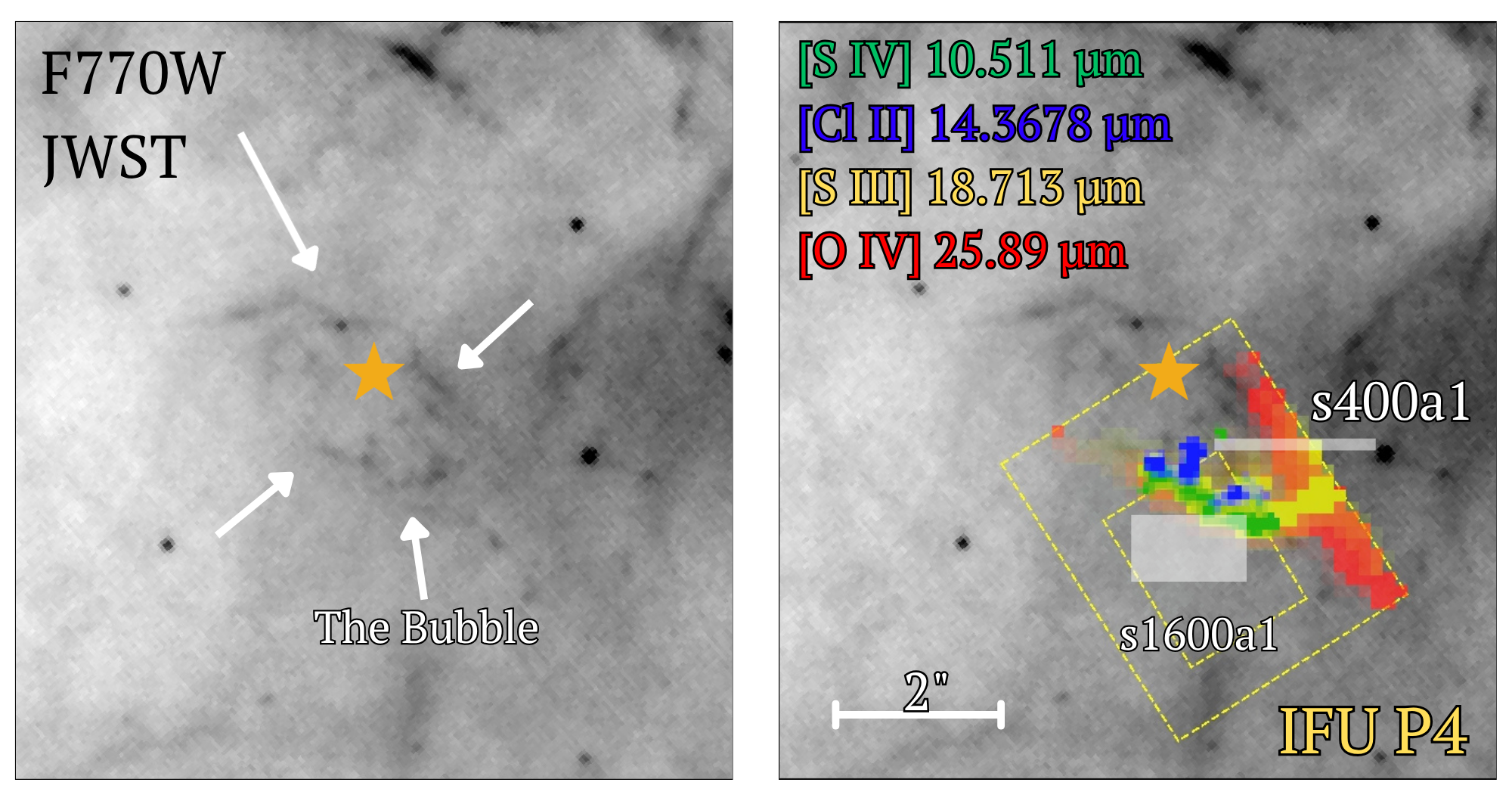}
    \caption{F770W image in the vicinity of P4. Arrows point to the bright rim of the bubble structure. Included is narrow band images of \siv, \neii, \clii, \siii, and \oiv. The narrow band image of P4 is the sum of emission from -1200 to -400\,\kms. The locations of FS s1600a1 and s400a1 are shown in white. The gold star denotes the location of the CCO in each panel.}
    \label{fig:bubble}
\end{figure*}

The chemical composition provides an additional and potentially more significant constraint. The dense filaments identified in the \emph{JWST} data are characterized by a Si/S/Ar-rich composition, with substantially lower Ne and higher Si, S, and Ar abundances than expected for a simple O-rich composition. In contrast, the \citet{orlando25} model predicts that the unshocked ejecta are dominated by O, with smaller contributions from Ne, Si, and other species (see Table 2 in \citealt{orlando25}). The model therefore does not reproduce the detailed abundance pattern inferred for the densest \emph{JWST} filaments, although the values reported in their Table 2 refer to the whole unshocked ejecta. This difference may reflect limitations of the adopted progenitor structure, dust condensation \citep{Temim2026}, and/or the simplified nuclear network of the explosion model rather than a fundamental failure of the neutrino-driven explosion scenario. In particular, the \citet{orlando25} simulations adopt a spherically symmetric progenitor structure (see \citealt{wong17} and references therein). The authors noted that additional asymmetry in the pre-SN star, such as that produced by shell-burning instabilities or shell mergers, could enhance the complexity of the ejecta structure and produce denser, more intricate interior filaments \citep{arnett11,sa14,couch15,mj15}. Such processes are potentially relevant to the \emph{JWST} observations because they could simultaneously modify the chemical composition of the ejecta and increase the asymmetry and density contrast of the inner structures.

Overall, this qualitative comparison with \citet{orlando25} provides encouraging evidence that the filamentary network observed by \emph{JWST} can arise from a neutrino-driven explosion. The principal differences are not simply the presence or absence of O-rich material at low velocities, since the simulations contain O-rich ejecta throughout the inner remnant and predict a broad velocity distribution. Rather, the outstanding differences concern the density contrast, prominence, fine-scale complexity, and detailed chemical composition of the innermost filaments. 

Further tests could include extracting synthetic observations from the simulation through model volumes having the same projected size, location, and orientation as P2 and P4, and ideally generating synthetic \emph{JWST} line emission that accounts for density, temperature, ionization state, and abundance. Such an analysis could determine whether the differences between the observed and simulated velocity distributions arise primarily from intrinsic differences between the model and Cas A or from the different observational and numerical sampling of the unshocked ejecta. This represents an important avenue for future work and would provide a more quantitative test of neutrino-driven explosion models and whether a shell-merger event in the progenitor can reproduce the complex morphology and chemical structure revealed by the observations.

\subsection{Is The Bubble Related to Cas A's CCO?}\label{section: bubble}

We identify a ``bubble"-like structure in the F770W image that surrounds the location of the CCO \citep{tananbaum99,chakrabarty01}. Of the mosaics obtained in this program, the bubble most strongly emits in F770W, seen in Figure \ref{fig:bubble}. This elliptical structure is roughly 2.82$^{\prime\prime}$ by 1.81$^{\prime\prime}$, rotated 35 degrees South of West, and is centered at 23:23:27.9552 58:48:41.692. The thin ring of emission is not smoothly elliptical and has substructure. For the unshocked ejecta, the F770W filter is most sensitive to the \arii\ line and continuum emission, as well as a small contribution from \ariii. The bubble is not clearly defined in either F560W or F1000W, the adjacent filters. In fact, the bubble is also not clearly defined in the other images obtained with this program. This potentially indicates this structure is dominated by \arii\ in F770W and not by a continuous emission source. Indeed, the brightest \arii\ filament in our sample is region B which, as we will address next, closely resembles the morphology of the bubble. 

The south-western edge of the bubble resides inside the footprint of P4. Several ions (\arii, \ariii, \siv, \neii, \arv, \clii, \neiii, \siii, \oiv) show an arc-like structure in their spectra between $-$1200 and $-$400\,\kms, with the brightest emission being near $-$700\,\kms, which corresponds to region B. Narrow band images of these velocity slices between -1200 and -400\,\kms\ in P4 are shown in Figure \ref{fig:bubble}. The outlines of channel 1 and channel 4 are shown to emphasize the spatial extent of the data. \siii\ and \oiv\ are present in channel 4, so the narrow-band images occupy the entire FOV. \neii\ and \clii\ are present in channel 3, so the data do not entirely fill the channel 4 FOV. Finally, \siv\ is in channel 2, which has a smaller FOV than channels 3 and 4. The location of the CCO is depicted with a gold star. The edge of the bubble is strongly traced by \siv, \neii, \siii, and \oiv. \clii\ emission is located interior to this rim and has a clumped appearance. \arvi\ is present in the NIRSpec FS in slits s400a1 and s1600a1. The line complex in s400a1 shows peaks coincident with filament B, but this is not true for the s1600a1 slit. Since s400a1 transverses the edge of the bubble, this could suggest that the \arvi\ emission is localized to the bubble region.

In light of recent work done by \citet{fransson24} and \citet{larsson25}, we investigate the possibility that this structure is related to the remnant CCO. Photoionization models for a pulsar wind nebula and a cooling neutron star are consistent with \emph{JWST} observations of narrow emission lines from a point source at the explosion center of SN~1987A. This was constrained by [\ion{Ca}{4}]\, 3.2068\,\um, [\ion{Ca}{5}]\, 4.1585\,\um, \arvi, \arii, \siv, \siii, and \clii, all of which are observed in the bubble except for Ca. The bubble is also reminiscent of the optical torus surrounding the CCO in SNR 1E 0102.2–7219 (E0102; \citealt{vogt18}). While the origin of this emission is unclear, high resolution optical observations show this torus to have a cavity-like structure with a sharply-defined inner edge \citep{vogt18,suherli26}. 

If the radial velocity of the CCO is -700\,\kms, as suggested by the $v_{meas.}$ of region B, the total kick velocity would be 770\,\kms, assuming a transverse velocity of 330\,\kms \citep{thor01}. This is extreme with respect to the current population of neutron stars, which have typical values of 300 - 400 \,\kms \citep{Hobbs05,igoshev20}. We may also consider that the CCO could sit in the space between regions B and C. The center of this space is located at $-125$\,\kms, which corresponds to a total kick velocity of 350\,\kms. Further photoionization models including excitation by a cooling neutron star or pulsar wind nebular are needed to give more weight to the interpretation of the bubble as a structure influenced by the CCO. NIR observations below 2.87\,\um\ may also provide interesting diagnostics of ejecta excited by both the RS and compact object. This object remains undetected outside of X-ray wavelengths, and pursuing the possible interaction between the CCO and surrounding ejecta would enable constraints on the evolution of this young neutron star.

\section{Conclusions}

In this paper, we analyze the 3D distribution, kinematic structure, chemical abundance, and density of unshocked ejecta filaments in Cassiopeia A as observed by two MRS IFU pointings and four NIRSpec fixed slit spectra initially presented in \citet{milisav2024_casa_jwst}.

We detect 15 emission lines in the near- and mid-IR that probe unshocked ejecta filaments between $-3500$\,\kms\ and $+4000$\,\kms. We also provide candidate identifications for near-IR features at 3.09, 4.03, and 4.76 \um. We reconstruct columns of unshocked ejecta in 3D and observe filaments as small as $\gtrsim$0.01\,pc across all ions. We find the densest interior ejecta filaments occupy $\sim5-60\%$ of the volume of the P2 and P4 columns, although diffuse ejecta is present throughout the interior. 

The chemical abundances of the densest filaments examined here are likely dominated by a Si/S/Ar-rich composition. We utilize line flux measurements from a representative sample of bright filaments as well as line emission ratios predicted by photoionization-recombination models of both O-rich and Si-rich ejecta. Although some measured ratios are reproduced by both compositions, we ultimately disfavor the O-rich composition as this would be thermally unstable. Ejecta dominated by a Si/S/Ar-rich composition supports the idea that the progenitor of Cas A underwent a shell merger before exploding.

In contrast to current high-resolution hydrodynamical models,  the observations show that dense filaments run through the length of the remnant as opposed to a cage of material with a diffuse interior. Additional observations probing different lines of sight and sophisticated radiation transport of simulations are needed to confirm global differences between Cas A's ejecta and theoretical predictions. Asymmetries seeded or enhanced in the progenitor by a shell merger or other turbulent or unstable, internal phenomena \citep{sa14,mj15} may have a strong impact on the morphology and chemical abundances in the ejecta. 
    
We identify a novel structure surrounding the location of the CCO in the F770W image. \clii\ emission is detected mostly strongly within this region, which also shows strong \arvi\ emission. Both lines are predicted to be excited by a PWN or CNS. In MRS spectroscopy, we also find \siv, \neii, \siii, and \oiv\ spatially coincident with the bubble, corresponding to a velocity range of $-1200\,$\kms\ to $-400$\,\kms. Further spatial coverage of this region in the near- and mid-IR would provide a more complete kinematic map of the complex interior ejecta structure, including the bubble. This in turn could provide insight in the interaction between a young neutron star and supernova ejecta.

\section{Acknowledgments}

This work is based on observations made with the NASA/ESA/CSA James Webb Space Telescope. The data were obtained from the Mikulski Archive for Space Telescopes at the Space Telescope Science Institute, which is operated by the Association of Universities for Research in Astronomy, Inc., under NASA contract NAS 5-03127 for JWST. These observations are associated with program \#1947. Support for program \#1947 was provided by NASA through a grant from the Space Telescope Science Institute, which is operated by the Association of Universities for Research in Astronomy, Inc., under NASA contract NAS 5-03127. Distribution Statement A. Approved for public release: distribution unlimited.

D.D. acknowledges support from the Philanthropic Education Organization Scholar Award. 
D.M. acknowledges NSF support from grants PHY-2209451 and AST-2206532. 
J.M.L. was supported by basic research funds of the Office of Naval Research.
S.O. acknowledges financial contribution from the PRIN 2022 (20224MNC5A), funded by European Union – Next Generation EU and from the INAF Theory Grant “Supernova remnants as probes for the structure and mass-loss history of the progenitor systems”.
T.T. acknowledges support from NASA grant JWST-GO-01947, NSF grant AST-2205314, and the NASA ADAP award 80NSSC23K1130.
I.D.L. acknowledges funding from the European Research Council (ERC) under the European Union’s Horizon 2020 research and innovation programme DustOrigin (ERC-2019-StG-851622) and funding from the Belgian Science Policy Office (BELSPO) through the PRODEX project ``JWST/MIRI Science exploitation'' (C4000142239). 
Work by R.G.A. was supported by NASA under award number 80GSFC24M0006.
H.T.J. is grateful for support by the German Research Foundation (DFG) through the Collaborative Research Centre ``Neutrinos and Dark Matter in Astro- and Particle Physics (NDM),'' Grant No.\ SFB-1258-283604770, and under Germany's Excellence Strategy through the Cluster of Excellence ORIGINS EXC-2094-390783311.
D.J.P. acknowledges support from the Chandra X-ray Center, which is operated by the Smithsonian Institution under NASA contract NAS8-03060. 
P.P.P.  acknowledges support from the Smithsonian Institution and the Chandra X-ray Center through NASA contract NAS8-03060.
W.P.B. acknowledges support from the JHU Center for Astrophysical Sciences.
M.M. acknowledges STFC Consolidated grant (ST/W000830/1).

All the {\it JWST} data used in this paper can be found in MAST: \dataset[10.17909/r36q-1279]{http://dx.doi.org/10.17909/r36q-1279}.

\emph{Facilities:} JWST(MIRI), JWST(NIRSpec)

\bibliography{bib}{}
\bibliographystyle{aasjournalv7.1}

\appendix

\begin{deluxetable*}{ clllcllllr}
\linespread{0.75}
\setlength{\tabcolsep}{9pt} 
\tablecaption{P4 Line Fluxes}
\tablecolumns{10}
%\tablewidth{0pt}
\tablehead{ ID	&	$v_\textrm{meas.}$	&	$v_{min}$	&	$v_{max}$	&	Assumed Ion	&	$\lambda_\textrm{rest}$ &	$\lambda_\textrm{meas.}$	&	Flux &Error& Mass Estimate\\ 
	&	(km\,s$^{-1}$)	&	(km\,s$^{-1}$)	&	(km\,s$^{-1}$)	&		&	($\mu$m)	&	($\mu$m)	&	(10$^{-13}$  &(10$^{-13}$ & ($M_{\sun}$)\\
    &&&&&&&W\,cm$^{-2}$ & W\,cm$^{-2}$& O - Si/S/Ar\\
    &&&&&&& sr$^{-1}$) & sr$^{-1}$) & rich}
\startdata
A	&	-2450	&	-2450	&	-2150	&	[\ion{Ar}{3}]	&	8.991	&	8.918	&	2.49	&	0.32	&                 1.5e-3 - 3.2e-5\\
	&		&		&		&	[\ion{S}{4}]	&	10.511	&	10.425	&	34.55	&	0.55& 8.9e-4 - 4.2e-5	\\
	&		&		&		&	[\ion{Ar}{5}]	&	13.1022	&	12.995	&	3.26	&	0.16& 2.2e-5 - 3.7e-6	\\
	&		&		&		&	[\ion{S}{3}]	&	18.713	&	18.560	&	12.44	&	0.44& 1.2e-2 - 1.9e-4	\\
	&		&		&		&	[\ion{O}{4}]	&	25.89	&	25.679	&	146.88	&	3.60& 2.6e-3 - 1.1e-3	\\
B	&	-700	&	-1200	&	-400	&	[\ion{Ar}{2}]	&	6.985	&	6.969	&	15.43	&	0.49&                    2.6e-3 - 3.5e-3	\\
	&		&		&		&	[\ion{Ar}{3}]	&	8.991	&	8.970	&	14.46	&	0.38&                    8.8e-3 - 1.9e-4	\\
	&		&		&		&	[\ion{S}{4}]	&	10.511	&	10.486	&	33.10	&	0.56& 8.6e-4 - 4.0e-5	\\
	&		&		&		&	[\ion{Ne}{2}]	&	12.814	&	12.784	&	1.07	&	0.17&7.7e-4 - 2.2e-4	\\
	&		&		&		&	[\ion{Ar}{5}]	&	13.1022	&	13.072	&	3.28	&	0.13& 2.2e-5 - 3.8e-6	\\
	&		&		&		&	[\ion{Cl}{2}]	&	14.3678	&	14.334	&	1.46	&	0.10& 5.0e-3 - 6.8e-4	\\
	&		&		&		&	[\ion{S}{3}]	&	18.713	&	18.669	&	23.05	&	0.45& 2.2e-2 - 3.6e-4	\\
	&		&		&		&	[\ion{O}{4}]	&	25.89	&	25.830	&	133.77	&	3.27& 2.3e-3 - 9.7e-4	\\
C	&	150	&	-200	&	500	&	[\ion{Ar}{2}]	&	6.985	&	6.988	&	13.93	&	0.31& 2.4e-3 - 3.1e-3	\\
	&		&		&		&	[\ion{Ar}{3}]	&	8.991	&	8.995	&	18.88	&	0.31& 1.1e-2 - 2.4e-4	\\
	&		&		&		&	[\ion{S}{4}]	&	10.511	&	10.516	&	52.44	&	0.55& 1.3e-3 - 6.3e-5	\\
	&		&		&		&	[\ion{Ne}{2}]	&	12.814	&	12.820	&	7.36	&	0.14	&5.2e-3 - 1.5e-3\\
	&		&		&		&	[\ion{Ar}{5}]	&	13.1022	&	13.109	&	4.70	&	0.17& 3.2e-5 - 5.4e-6 	\\
	&		&		&		&	[\ion{Cl}{2}]	&	14.3678	&	14.375	&	0.91	&	0.07& 3.1e-3 - 4.3e-4	\\
	&		&		&		&	[\ion{Ne}{3}]	&	15.555	&	15.563	&	6.24	&	0.13& 2.3e-4 - 5.9e-5	\\
	&		&		&		&	[\ion{S}{3}]	&	18.713	&	18.722	&	37.81	&	0.44	&3.6e-2 - 5.9e-4\\
	&		&		&		&	[\ion{O}{4}]	&	25.89	&	25.903	&	286.52	&	3.71	&5.0e-3 - 2.1e-3\\
D	&	1900	&	1740	&	2000	&	[\ion{S}{4}]	&	10.511	&	10.578	&	11.00	&	0.32& 2.8e-4 - 1.3e-5	\\
	&		&		&		&	[\ion{S}{3}]	&	18.713	&	18.832	&	3.13	&	0.24& 3.0e-3 - 4.9e-5	\\
	&		&		&		&	[\ion{O}{4}]	&	25.89	&	26.054	&	39.20	&	1.98& 6.8e-4 - 2.8e-4	\\
E	&	2500	&	2400	&	2600	&	[\ion{S}{4}]	&	10.511	&	10.599	&	6.06	&	0.31& 1.6e-4 - 7.3e-6	\\
	&		&		&		&	[\ion{S}{3}]	&	18.713	&	18.869	&	0.87	&	0.23& 8.6e-4 - 1.4e-5	\\
	&		&		&		&	[\ion{O}{4}]	&	25.89	&	26.106	&	14.12	&	1.73& 2.4e-4 - 1.0e-4	\\
F	&	3100	&	3000	&	3250	&	[\ion{Ar}{2}]	&	6.985	&	7.057	&	1.04	&	0.16& 1.8e-4 - 2.3e-4	\\
	&		&		&		&	[\ion{Ar}{3}]	&	8.991	&	9.084	&	2.67	&	0.177& 1.6e-3 - 3.4e-5	\\
	&		&		&		&	[\ion{S}{4}]	&	10.511	&	10.620	&	14.29	&	0.29	& 3.6e-4 - 1.7e-5\\
	&		&		&		&	[\ion{S}{3}]	&	18.713	&	18.906	&	5.94	&	0.24& 5.7e-3 - 9.3e-5	\\
	&		&		&		&	[\ion{O}{4}]	&	25.89	&	26.158	&	52.18	&	1.99& 9.1e-4 - 3.8e-4	\\
G	&	3300	&	3200	&	3500	&	[\ion{Ar}{2}]	&	6.985	&	7.062	&	6.12	&	0.24& 1.0e-3 - 1.4e-3	\\
	&		&		&		&	[\ion{Ar}{3}]	&	8.991	&	9.090	&	8.71	&	0.20& 5.3e-3 - 1.1e-4	\\
	&		&		&		&	[\ion{S}{4}]	&	10.511	&	10.627	&	25.61	&	0.34& 6.5e-4 - 3.1e-5	\\
	&		&		&		&	[\ion{Ar}{5}]	&	13.1022	&	13.246	&	1.89	&	0.11& 1.3e-5 - 2.2e-6	\\
	&		&		&		&	[\ion{Ne}{3}]	&	15.555	&	15.726	&	0.62	&	0.09& 2.3e-5 - 5.8e-6	\\
	&		&		&		&	[\ion{S}{3}]	&	18.713	&	18.919	&	13.95	&	0.30& 1.3e-2 - 2.2e-4	\\
	&		&		&		&	[\ion{O}{4}]	&	25.89	&	26.175	&	118.24	&	2.30& 2.1e-3 - 8.6e-4	\\
H	&	3450	&	3400	&	4000	&	[\ion{Ar}{2}]	&	6.985	&	7.065	&	4.85	&	0.45	& 8.3e-4 - 1.1e-3\\
	&		&		&		&	[\ion{Ar}{3}]	&	8.991	&	9.094	&	6.14	&	0.32	& 3.3e-3 - 7.9e-5\\
	&		&		&		&	[\ion{S}{4}]	&	10.511	&	10.632	&	11.80	&	0.49	& 3.0e-4 - 1.4e-5\\
	&		&		&		&	[\ion{S}{3}]	&	18.713	&	18.928	&	7.67	&	0.40	& 7.3e-3 - 1.2e-4\\
	&		&		&		&	[\ion{O}{4}]	&	25.89	&	26.188	&	179.81	&	3.32	& 3.1e-3 - 1.3e-3 \\
    \enddata
\label{tab: lineflux P4}
\end{deluxetable*}
\label{tab: lineflux P4}

\begin{deluxetable*}{ clllcllllr}
\linespread{0.9}
\setlength{\tabcolsep}{9pt} 
\tablecaption{P2 Line Fluxes}
\tablecolumns{2}
%\tablewidth{0pt}
\tablehead{ ID	&	$v_\textrm{meas.}$	&	$v_{min}$	&	$v_{max}$	&	Assumed Ion	&	$\lambda_\textrm{rest}$ &	$\lambda_\textrm{meas.}$	&	Flux &Error& Mass Estimate\\ 
	&	(km\,s$^{-1}$)	&	(km\,s$^{-1}$)	&	(km\,s$^{-1}$)	&		&	($\mu$m)	&	($\mu$m)	&	(10$^{-13}$  &(10$^{-13}$ & ($M_{\sun}$)\\
    &&&&&&&  W\,cm$^{-2}$ & W\,cm$^{-2}$& O - Si/S/Ar\\
    &&&&&&& sr$^{-1}$) & sr$^{-1}$) & rich}
\startdata
I	&	-2350	&	-2650	&	-2150	&	[\ion{Ar}{3}]	&	8.991	&	8.921	&	2.70	&	0.16& 1.6e-3 - 3.5e-5	\\
	&		&		&		&	[\ion{S}{4}]	&	10.511	&	10.429	&	15.13	&	0.41& 4.3e-4 - 1.8e-5	\\
	&		&		&		&	[\ion{S}{3}]	&	18.713	&	18.566	&	7.51	&	0.33& 7.3e-3 - 1.2e-4	\\
	&		&		&		&	[\ion{O}{4}]	&	25.89	&	25.687	&	41.98	&	2.60& 7.2e-4 - 3.0e-4	\\
J	&	-1300	&	-1650	&	-1100	&	[\ion{Ar}{2}]	&	6.985	&	6.955	&	10.84	&	0.38& 1.9e-3 - 2.4e-3	\\
	&		&		&		&	[\ion{Ar}{3}]	&	8.991	&	8.952	&	10.90	&	0.26& 6.6e-3 - 1.4e-4	\\
	&		&		&		&	[\ion{S}{4}]	&	10.511	&	10.465	&	27.54	&	0.52& 7.1e-4 - 3.3e-5	\\
	&		&		&		&	[\ion{S}{3}]	&	18.713	&	18.632	&	21.28	&	0.55& 2.0e-2 - 3.3e-4	\\
	&		&		&		&	[\ion{O}{4}]	&	25.89	&	25.778	&	95.41	&	3.29& 1.7e-3 - 6.9e-4	\\
K	&	-50	&	-150	&	250	&	[\ion{Ar}{2}]	&	6.985	&	6.984	&	1.36	&	0.26& 2.3e-4 - 3.1e-4	\\
	&		&		&		&	[\ion{S}{4}]	&	10.511	&	10.509	&	5.34	&	0.37& 1.4e-4 - 6.5e-6	\\
	&		&		&		&	[\ion{Ne}{2}]	&	12.814	&	12.812	&	5.30	&	0.24& 3.8e-3 - 1.1e-3	\\
	&		&		&		&	[\ion{Ne}{3}]	&	15.555	&	15.552	&	4.20	&	0.24& 1.6e-4 - 4.0e-5	\\
	&		&		&		&	[\ion{S}{3}]	&	18.713	&	18.710	&	2.39	&	0.39& 2.3e-3 - 3.7e-5	\\
	&		&		&		&	[\ion{O}{4}]	&	25.89	&	25.886	&	21.29	&	2.71& 3.6e-4 - 1.5e-4	\\
L	&	900	&	700	&	1150	&	[\ion{S}{4}]	&	10.511	&	10.543	&	10.68	&	0.39& 3.2e-4 - 1.3e-5	\\
	&		&		&		&	[\ion{S}{3}]	&	18.713	&	18.769	&	1.73	&	0.34& 1.6e-3 - 2.7e-5	\\
	&		&		&		&	[\ion{O}{4}]	&	25.89	&	25.968	&	14.34	&	2.98& 2.4e-4 - 1.0e-4	\\
M	&	1600	&	1400	&	1750	&	[\ion{Ar}{3}]	&	8.991	&	9.039	&	1.34	&	0.13& 8.2e-4 - 1.7e-5	\\
	&		&		&		&	[\ion{S}{4}]	&	10.511	&	10.567	&	11.11	&	0.34	& 2.8e-4 - 1.3e-5\\
	&		&		&		&	[\ion{S}{3}]	&	18.713	&	18.813	&	1.59	&	0.31& 1.5e-3 - 2.5e-5	\\
	&		&		&		&	[\ion{O}{4}]	&	25.89	&	26.028	&	11.94	&	2.55& 2.1e-4 - 8.7e-5	\\
N	&	3850	&	3600	&	4250	&	[\ion{S}{4}]	&	10.511	&	10.646	&	12.05	&	0.41& 3.1e-4 - 1.5e-5	\\
	&		&		&		&	[\ion{S}{3}]	&	18.713	&	18.953	&	4.35	&	0.30& 4.1e-3 - 6.8e-5	\\
	&		&		&		&	[\ion{O}{4}]	&	25.89	&	26.222	&	95.51	&	2.98& 1.7e-3 - 6.9e-4	\\
    \enddata
\end{deluxetable*}
\label{tab: lineflux P2}

\begin{deluxetable*}{ccccccc}[]
\linespread{1.0}
\setlength{\tabcolsep}{7pt} 
\tablecaption{Fixed Slit Measured Wavelengths and Line Fluxes}
\tablecolumns{7}
%\tablewidth{0pt}
\tablehead{
\colhead{Slit Name} & \colhead{Assumed Velocity} & \colhead{Measured Wavelength} & \colhead{Implied Rest} & \colhead{Identification} & \colhead{Flux} & \colhead{$\sigma_F$} \\
\colhead{} & \colhead{(\kms)} & \colhead{(\um)} & \colhead{Wavelength (\um)} & \colhead{} & \colhead{($10^{-14}$ W/sr/cm$^2$)} & \colhead{($10^{-14}$ W/sr/cm$^2$)}
}
\startdata
s200a2	&	$	-1232	\pm	400	$	&	3.0791	&	3.0918		&	UID 1	&	14.8 &	1.22	\\
	&						&	4.0200	&	4.0366		&	UID 2	&	23.1	&	1.66	\\
	&						&	4.5106	&	4.5292\tablenotemark{a}	&	[\ion{Ar}{6}]	&	7.63	&	1.05	\\
	&						&	4.7435	&	4.7631		&	UID 3	&	2.88	&	1.22	\\
s400a1	&	$	-610	\pm	9.5	$	&	3.0849	&	3.0912			&	UID 1&	15.7	&	1.23	\\
	&						&	4.0292	&	4.0374		&	UID 2	&	9.96	&	1.05	\\
	&						&	4.4920\tablenotemark{b}	&	4.4880\tablenotemark{a}	&	[\ion{Mg}{4}]	&	33.9\tablenotemark{c}&	1.76	\\
	&						&	4.5217	&	4.5292\tablenotemark{a}	&	[\ion{Ar}{6}]	&	56.5	&	2.55	\\
	&						&	4.7545	&	4.7642		&	UID 3&	6.92	&	99.5	\\
s400a1	&	$	3475	\pm	31.8	$		&	3.1284	&	3.0926		&	UID 1&	23.5	&	1.53	\\
	&						&	4.0850	&	4.0382		&	UID 2	&	8.95	&	1.1	\\
	&						&	4.5443	&	4.4880\tablenotemark{a}		&	[\ion{Mg}{4}]	&	38.6	&	1.76	\\
	&						&	4.8220	&	4.7668		&	UID 3	&	9.66	&	1.19	\\
s200a1	&	$	189	\pm	3.5	$	&	3.0913	&	3.0894		&	UID 1	&	9.4	&	1.09	\\
	&						&	4.4908	&	4.4880\tablenotemark{a}	&	[\ion{Mg}{4}]	&	57.7	&	2.26	\\
	&						&	4.5321	&	4.5292\tablenotemark{a}	&	[\ion{Ar}{6}]	&	23.5	&	1.53	\\
s1600a1	&	$	716	\pm	206.0	$	&	3.0935	&	3.0861		&	UID 1	&	17.3	&	1.42	\\
	&						&	4.0394	&	4.0298		&	UID 2	&	12.7	&	1.35	\\
	&						&	4.5018	&	4.4880	\tablenotemark{a}	&	[\ion{Mg}{4}]	&	70.1 &	2.55	\\
	&						&	4.5369	&	4.5292	\tablenotemark{a}	&	[\ion{Ar}{6}]	&	28.3	&	1.70	\\
	&						&	4.7628	&	4.7514		&	UID 3	&	6.15	&	1.35	\\
\enddata
\tablenotetext{a}{Actual rest wavelengths of [\ion{Mg}{4}]\ and [\ion{Ar}{6}].}
\tablenotetext{b}{The implied velocity for this measured wavelength is 267\,\kms.}
\tablenotetext{c}{Line flux integration bounds are $-300$ to $1000$\,\kms.}
\end{deluxetable*}\label{tab: FS fluxes}

\end{document}